# Magnetoelectric Control of Antiferromagnetic Domains in a *PT*-Symmetric Cairo Lattice

Jeongsoo Park[1], Ana-Marija Nedić[2], Pahuni Jain[2], Shukun Li[1], Shangjie Zhang[3], Saegyeol Jung[3], Frank Y. Gao[3], Edoardo Baldini[3], Chris Leighton[2], Turan Birol[2], Yiqing Hao[4*], and Xianghan Xu[1*]

[1] *School of Physics and Astronomy, University of Minnesota Twin Cities, Minneapolis, MN 55455, USA*

[2] *Department of Chemical Engineering and Materials Science, University of Minnesota Twin Cities, Minneapolis, MN 55455, USA*

[3] *Department of Physics, The University of Texas at Austin, Austin, TX 78712, USA*

[4] *Neutron Division, Oak Ridge National Laboratory, Oak Ridge, TN 37831, USA*

haoy@ornl.gov

xu001395@umn.edu

## Abstract

Controlling the antiferromagnetic order parameter in fully compensated antiferromagnets is a central challenge in spintronics, as the absence of net magnetization limits conventional magnetic-field-based manipulation. Here, we demonstrate a symmetry-guided approach to Néel vector control in the *PT*-symmetric Cairo-lattice antiferromagnet $K_2CoP_2O_7$. Despite the absence of spontaneous magnetization, an applied magnetic field selectively stabilizes symmetry-related antiferromagnetic domains, enabling reversible control of the Néel vector without a conventional metamagnetic transition. Single-crystal neutron diffraction directly reveals the field-induced redistribution of magnetic domains captured by a minimal model with fourfold in-plane anisotropy and biquadratic coupling in an applied magnetic field. Furthermore, the *PT*-symmetric magnetic order gives rise to a magnetic toroidal moment that couples to the cross product of the applied electric and magnetic fields, resulting in an off-diagonal magnetoelectric response and electrical readout of distinct magnetic domain states. By applying electric and magnetic fields simultaneously, we further achieve preferential selection of time-reversal domains and a sizable linear magnetoelectric response. Our findings thus establish a general strategy for magnetic-field control and electrical detection of compensated antiferromagnets with rotation-related Néel vector orientations, providing a foundation for multifunctional antiferromagnetic domain engineering.

## Introduction

Antiferromagnetic (AFM) materials have emerged as a promising platform for next-generation information storage and computing technologies, owing to their negligible stray magnetic fields, robustness against external magnetic perturbations, and potential for ultrafast spin dynamics [1-4]. Harnessing these advantages requires reliable manipulation of AFM domains, which remains challenging because the absence of net magnetization forbids direct Zeeman coupling to external magnetic fields, thus limiting the use of conventional magnetic-field-based control methods. Nevertheless, substantial progress has been made in AFM domain engineering through various external stimuli, including fields, current, light, and ultrafast excitation [5-8]. Magnetic-field-driven domain control has been demonstrated in weak ferromagnets, where Dzyaloshinskii-Moriya interactions, for example, produce a small net magnetic moment that couples to the applied field, allowing selective stabilization of AFM domains [9]. Magnetic fields can also tune the symmetry of the AFM order itself, thereby controlling topological states, as in the axion insulator candidates $MnBi_2Te_4$ and $EuIn_2As_2$ [10,11]. Electric-field control provides another powerful approach, through multiferroic or magnetoelectric coupling. Representative examples include $BiFeO_3$, where ferroelectric switching is coupled to the reorientation of magnetic order [12], $Cr_2O_3$, where combined electric and magnetic fields enable selection of time-reversed AFM domains [13-15], and $RbFe(SO_4)_2$, where electric fields can manipulate magnetic chirality [16]. Electrical currents offer additional possibilities, as demonstrated by spin-orbit-torque-driven Néel vector switching in CuMnAs [17,18] and current-assisted control of magnetic chirality in MnP [19]. More recently, strain has emerged as an effective means of AFM domain engineering through magnetoelastic coupling, particularly in altermagnets such as α-MnTe [20], where uniaxial strain can select magnetic domains and modify the anomalous Hall response. These developments demonstrate that AFM domains can be manipulated via diverse physical mechanisms, with the choice of control parameters closely linked to the underlying magnetic symmetry and interactions. Beyond achieving domain switching itself, an important additional direction is to establish predictable relationships between external stimuli, domain configurations, and measurable macroscopic responses, thereby enabling both controlled manipulation and functional readout of AFM states.

Magnetic-field-driven domain control has traditionally been a primary approach to manipulating magnetic order, because of its experimental simplicity and direct coupling to magnetic degrees of freedom. While magnetic fields readily manipulate antiferromagnetic domains in weak ferromagnets by coupling to the net magnetization arising from spin canting, domains in fully compensated antiferromagnets couple to magnetic fields only weakly, at second order in the field, thus necessitating alternative control mechanisms. In fully compensated collinear antiferromagnets, described by the Néel vector $\mathbf{L}$, the leading coupling to a magnetic field arises indirectly through the field-induced magnetization. The resulting energy is quadratic in the field and, at leading order, even under $\mathbf{L} \rightarrow -\mathbf{L}$, so it cannot distinguish antiparallel Néel vectors, making 180° domain reversal by magnetic fields alone not allowed. However, the anisotropic magnetic susceptibility ($\chi_{\perp}$ and $\chi_{\parallel}$) makes the dependence of the field-induced energy on the orientation of $\mathbf{L}$ relative to the field ($\mathbf{H}$) explicit, given by $-\chi_{\perp}H^2 + (\chi_{\perp} - \chi_{\parallel})\left(\hat{\mathbf{L}} \cdot \mathbf{H}\right)^2$. This allows an applied magnetic field to select between domains with different Néel-vector axes, providing a route to non-180° domain control. In particular, when long-range AFM order breaks the point-group symmetry of the paramagnetic phase, multiple symmetry-equivalent domains with distinct Néel vector orientations can emerge. An applied magnetic field can lift the degeneracy between these domains and preferentially stabilize particular orientations, enabling controlled redistribution of AFM domain populations and effective reorientation of the Néel vector. This symmetry-based mechanism does not require weak ferromagnetism or intrinsic polar order, potentially offering a broadly applicable strategy for AFM domain engineering. Furthermore, in antiferromagnets where the magnetic order exhibits a symmetry-allowed and sizable coupling to the electric polarization, such as linear magnetoelectrics or spin-driven multiferroics, AFM domains with opposite Néel vectors exhibit opposite linear magnetoelectric responses. Such coupling enables the probing of AFM domain states through electrical measurements and their manipulation through applied electric and magnetic fields, establishing a connection between magnetic domain manipulation and functional response [1,3,21,22].

In this work, we investigate single crystals of $K_2CoP_2O_7$, which exhibit collinear AFM order below a Néel temperature of approximately 10 K, with spins confined to the basal plane. Although the crystallographic structure is tetragonal, with equivalent $a$ and $b$ axes, the onset of magnetic order lowers the symmetry to the orthorhombic magnetic point group $m'mm$, giving rise to four symmetry-related Néel vector orientations with no measurable difference between $a$ and $b$ lattice parameters. Using magnetometry and neutron diffraction, we demonstrate that an applied magnetic field preferentially stabilizes domains with Néel vectors perpendicular to the field direction, resulting in magnetic-field-induced 90° domain reorientation. The underlying energy landscape and domain-selection mechanism are further supported by theoretical modeling. Importantly, the magnetic order breaks spatial inversion ($P$) and time-reversal ($T$) symmetries individually, while preserving their combined $PT$ symmetry, allowing a toroidal moment and off-diagonal magnetoelectric coupling. Consequently, field-driven domain selection produces dielectric plateaus, providing an electrical readout of the AFM domain configuration. In addition, by applying electric and magnetic fields simultaneously during cooling, we achieve preferential selection of magnetoelectric domains at low temperatures and observe a sizable field-induced electric polarization. These results establish $K_2CoP_2O_7$ as a platform for symmetry-guided AFM domain engineering and demonstrate a route toward controllable non-180° domain switching with associated magnetoelectric functionalities [22,23].

## Experimental

### *Crystal Growth*

Single crystals of $K_2CoP_2O_7$ were grown using a slow cooling method. Powders of $K_2CO_3$, $CoCO_3$, and $NH_4H_2PO_4$ in molar ratio 1:1:2 were first mixed and placed in a Pt crucible. The crucible was heated to 830 °C, dwelled for 10 hours, then cooled at 1 °C/h to 650° C in a furnace under flowing $N_2$ gas to prevent the oxidation of $Co^{2+}$. The furnace was then turned off for natural cooling, and the product single crystals, with typical dimensions of $2 \times 2 \times 0.5$ $mm^3$, were mechanically separated. Fig. 1(c) shows a photograph of an as-grown crystal. The single-crystal quality and crystallographic orientation were determined using x-ray Laue diffraction (Fig. S1).

### *Physical Property Measurements*

Magnetism and heat capacity were measured in a Quantum Design PPMS equipped with vibrating sample magnetometry (VSM) and heat capacity options, over temperature and magnetic field ranges of 2 to 300 K and -9 to 9 T, respectively. Dielectric and magnetoelectric current measurements were carried out using a QuadTech 7600 LCR meter and a Keithley 617 electrometer connected externally to a PPMS sample probe.

### *DFT*

Density functional theory (DFT) calculations were performed using the projector augmented-wave (PAW) method as implemented in the Vienna Ab initio Simulation Package (VASP). The PBEsol exchange-correlation functional was employed with a plane-wave energy cutoff of 600 eV. The on-site Coulomb interactions of Co $3d$ electrons were treated using the DFT+$U$ approach, with $U = 2.0$ eV and $J = 0.7$ eV. Structural relaxations were performed using a $4 \times 4 \times 3$ $k$-point mesh, with both atomic positions and lattice parameters optimized until the residual forces were below $10^{-3}$ eV/Å. Spin-orbit coupling (SOC) was included within the noncollinear magnetic formalism. Zone-center phonon calculations were performed using the finite-displacement method with a $2 \times 2 \times 2$ $k$-point mesh for the 48-atom unit cell containing four Co atoms. The electronic convergence criteria were set to $10^{-8}$ eV for phonon calculations [24-27].

### *Neutron Diffraction*

Single-crystal neutron diffraction measurements were performed using the DEMAND four-circle diffractometer at the High Flux Isotope Reactor (HFIR), Oak Ridge National Laboratory (ORNL). Diffraction data were collected below $T_N$, and magnetic Bragg reflections were analyzed to determine the magnetic propagation vector and refine the magnetic structure. To investigate magnetic-field-induced antiferromagnetic domain switching, the intensities of selected magnetic Bragg reflections were monitored as a function of magnetic field applied along the crystallographic $a$ axis. The field-dependent changes in magnetic Bragg intensities were used from magnetic structure refinement and to characterize the redistribution of antiferromagnetic domain populations using the Mag2Pol software package [28].

### *Raman*

Raman scattering measurements were performed using a continuous-wave laser (HÜBNER Photonics, Cobolt Samba) at 532 nm (2.33 eV). The laser beam was linearly polarized and focused by an NA = 0.42 objective (Mitutoyo, M Plan APO NIR 50x) onto the sample under normal incidence. The sample was mounted in a cryostat (Quantum Design, OptiCool) providing temperature control down to 3.7 K and an out-of-plane magnetic field up to 7 T. The scattered light was collected by the same objective, sent into a spectrograph (Horiba, iHR550) with a 1,800 grooves/mm diffraction grating and detected using a liquid-nitrogen-cooled camera (Teledyne, PyLoN 100). No analyzer was used for the detection. Two Bragg notch filters (OptiGrate, BNF 532) were used to suppress the Rayleigh scattering, allowing access to low-frequency Raman modes down to 15 $cm^{-1}$.

## Results

### a. Cairo lattice structure and collinear AFM order

In this work, we report, to the best of our knowledge, the first growth and systematic investigation of sizable single crystals of $K_2CoP_2O_7$. As shown in Fig. 1(a), $K_2CoP_2O_7$ crystallizes in a twisted melilite structure with space group $P4_2/mnm$ (No. 136), with lattice parameters $a = b = 7.8884(2)$ Å and $c = 11.3152(4)$ Å as obtained from powder x-ray diffraction (Fig. S1). Within a single layer in the $ab$ plane, the Co-P arrangement forms a Cairo lattice composed of a pentagonal network (Fig. 1(b)). The $Co^{2+}$ ions are coordinated by oxygen tetrahedra, and the resulting magnetic lattice forms an ideal square network. Neutron powder diffraction reports that this compound adopts a G-type antiferromagnetic structure with moments aligned in the $ab$-plane, magnetic space group $Pn'nm$, and magnetic point group $m'mm$ [29], where both the spins and the Néel vector are aligned along the $a$ axis. This magnetic point group does not allow a net magnetic dipole, or a magnetic octupole, since it has the anti-inversion $PT$ symmetry element. As a result, the system does not exhibit either weak-ferromagnetism or altermagnetism. Fig. 1(c) shows a representative single crystal used in this study, with sharp x-ray diffraction spots confirming its high crystalline quality. Fig. 1(d) presents the magnetic susceptibility as a function of temperature for fields applied parallel to the $a$ and $c$ axes, revealing a clear anomaly near 10 K that corresponds to the Néel temperature $T_N$. As shown in the inset, Curie-Weiss fitting yields parameters of $T_{CW}$ = -22.3(2) K and $\mu_{eff}$ = 4.5(3) $\mu_B$ for $\mathbf{H} \parallel \boldsymbol{a}$, and $T_{CW}$ = -14.3(2) K and $\mu_{eff}$ = 4.6(4) $\mu_B$ for $\mathbf{H} \parallel \boldsymbol{c}$. The extracted effective moments are significantly larger than the spin-only value 3.87 $\mu_B$ expected for a high-spin $Co^{2+}$ (S = 3/2) state, indicating a substantial unquenched orbital contribution. The relatively large negative $T_{CW}$ values in both directions confirm dominant antiferromagnetic interactions. Heat capacity measurements (Fig. S2) display a sharp peak at $T_N$, consistent with three-dimensional long-range AFM order. The transition remains robust and shifts only weakly under applied magnetic fields up to 9 T, while the extracted magnetic entropy approaches $R\ln(4)$ at high temperatures, further supporting the $S = 3/2$ state of $Co^{2+}$ ions. An $H$-$T$ magnetic phase diagram, constructed from additional magnetic susceptibility (Fig. S3) and heat capacity (Fig. S2) measurements at various magnetic fields, is presented in Fig. S4(d).

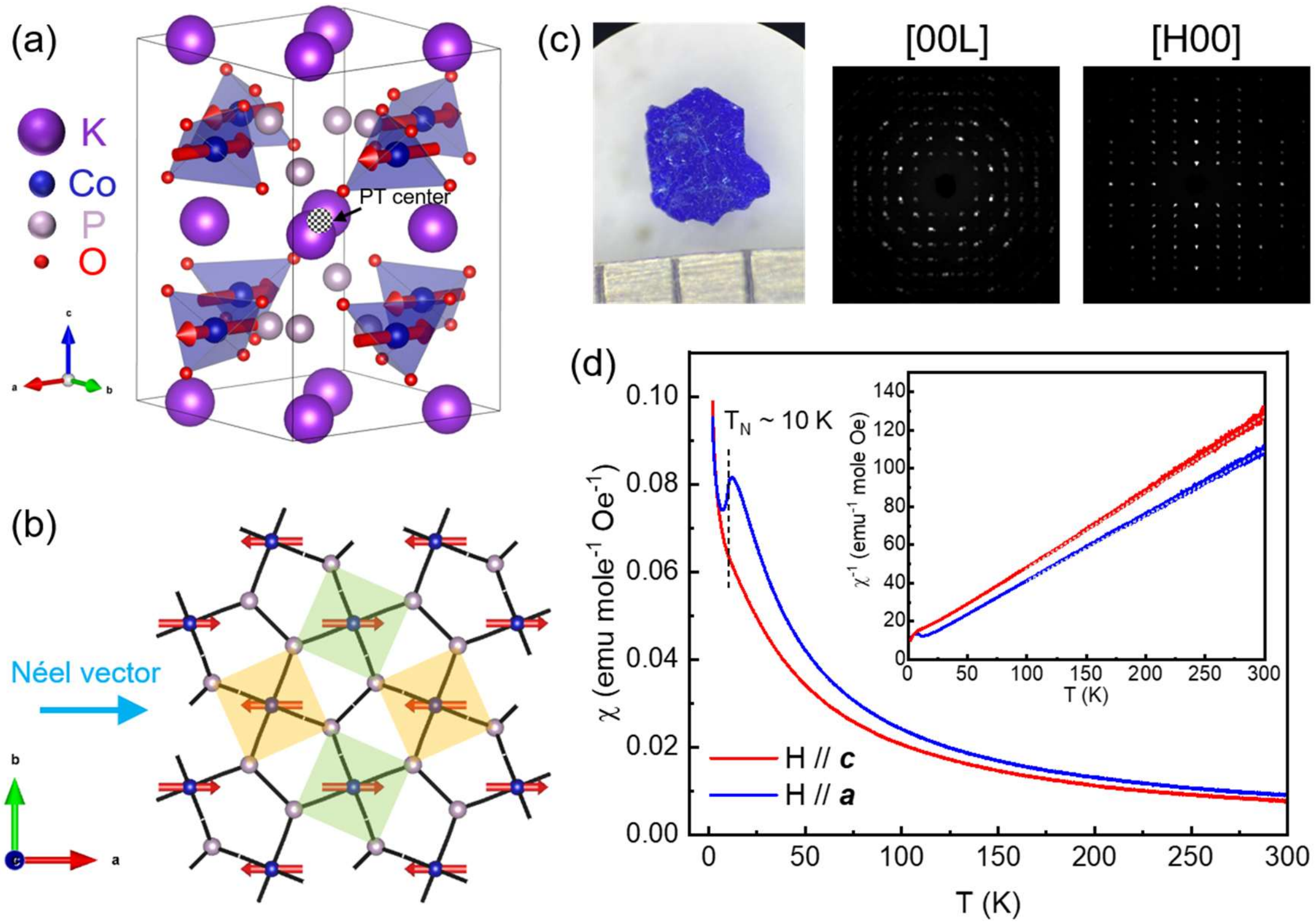

**Figure 1. Crystal and Magnetic Structures.** (a-b) The crystal and magnetic structure of $K_2CoP_2O_7$. Only Co and P ions are displayed in (b) to emphasize the pentagons and the square lattice formed by Co ions. The yellow and green shadows denote the two AFM sublattices. (c) A photo of the single crystal with ruler markings at 1 mm intervals, and x-ray diffraction patterns. (d) The magnetic susceptibility measured along the *a* and *c* axes, showing a magnetic transition near 10 K. The inset shows the inverse susceptibility and Curie-Weiss fits over the temperature range of 100-300 K.

## b. Field-induced AFM domain switching

The tetragonal crystal structure features equivalent *a* and *b* axes, implying that AFM domains with Néel vectors aligned along these directions are energetically degenerate. This symmetry provides a natural basis for 90° switching between distinct AFM domain states, which can also be seen from the magnetic order parameter, $m\Gamma_5^-(a, 0)$, having 4 symmetry-equivalent directions giving rise to 4 domains. It is well established that a magnetic field applied parallel to the ordered AFM spins can induce a spin-flop transition, in which the spins abruptly reorient perpendicular to the direction of the field. A similar mechanism operates here: as illustrated in Fig. 2(a), a magnetic field applied parallel to the spin direction tends to reorient spins perpendicular to the field. This process can be viewed as a spin-flop-type transition, but it differs from the conventional spin flop in a uniaxial antiferromagnet. In the latter, the field rotates **L** away from the unique easy axis into a hard direction, and the original state is recovered once the field is removed. In our case, the configuration with **L** perpendicular to the field coincides with a symmetry-equivalent easy axis. The anisotropic magnetic susceptibility then lowers the energy of domains with $\mathbf{L} \perp \mathbf{H}$ relative to those with $\mathbf{L} \parallel \mathbf{H}$, so the field-induced reorientation corresponds to a 90° switching between rotation-related domains rather than a transition into a new magnetic configuration, while the degeneracy between **L** and −**L** remains unaffected. This provides a phenomenological description of the switching process.

Magnetization measurements shown in Fig. 2(b-e) support this picture. When the magnetic field is applied along the *a* axis, the *M-H* curves remain smooth overall; however, the corresponding derivative d*M*/d*H* exhibits a shoulder-like anomaly. This feature indicates a field-induced reconfiguration process, which we attribute to a $90^{\circ}$ switching of AFM domains. In this scenario, domains with Néel vectors parallel to the applied field become energetically unfavorable and are progressively converted into domains with Néel vectors perpendicular to the field direction. In contrast, when the magnetic field is applied along the *c* axis, no such anomaly is observed in d*M*/d*H*, the derivative simply decreasing with increasing field magnitude. This is consistent with the spins being confined to the *ab* plane, such that a field along *c* remains perpendicular to the Néel vector for all domains. As a result, the field does not lift the degeneracy between domains with different in-plane Néel vector orientations and therefore does not induce domain switching. The presence and coupling of different antiferromagnetic domains to the external magnetic fields can also be understood from a simple phenomenological argument. The magnetic order parameter that reduces the symmetry of the paramagnetic parent phase ($P4_2/mnm.1'$ - #136.496) to the magnetic space group $Pn'nm$ (#58.395) transforms as the space group irrep $m\Gamma_5^-$ and has the direction $m\Gamma_5^-(a, 0)$. This order parameter direction is part of a family of 4 domains, which are $(a, 0)$, $(-a, 0)$, $(0, a)$, and $(0, -a)$, corresponding to the 4 directions of the Néel vector. The in-plane magnetic field $(H_x, H_y)$ transforms as a different irrep, $m\Gamma_5^+$. Using basic group theory arguments and the ISOTROPY Software Suite [30], we find that the lowest order coupling between the magnetic field and the $m\Gamma_5^-(a, b)$ order parameter in the Landau free energy expansion is in the fourth order, and consists of three terms:

$$\mathcal{F} = \gamma_i (a^2 + b^2)\left(H_x^2 + H_y^2\right) + \gamma_a \left(a^2 H_x^2 + b^2 H_y^2\right) + \gamma_q \left(ab H_x H_y\right).$$

The first term $\gamma_i$ corresponds to an isotropic biquadratic coupling, that does not differentiate between any of the four domains. For magnetic field applied along a cartesian axis, the quadrilinear coupling proportional to $\gamma_q$ vanishes, so the only term remaining is the anisotropic biquadratic coupling $\gamma_a$. Depending on the direction of $H$, this term differentiates between the pairs of domains $(\mp a, 0)$ vs $(0, \mp a)$, however, it cannot distinguish between opposite signs of the antiferromagnetic order parameter since it only enters the expression in the squared form.

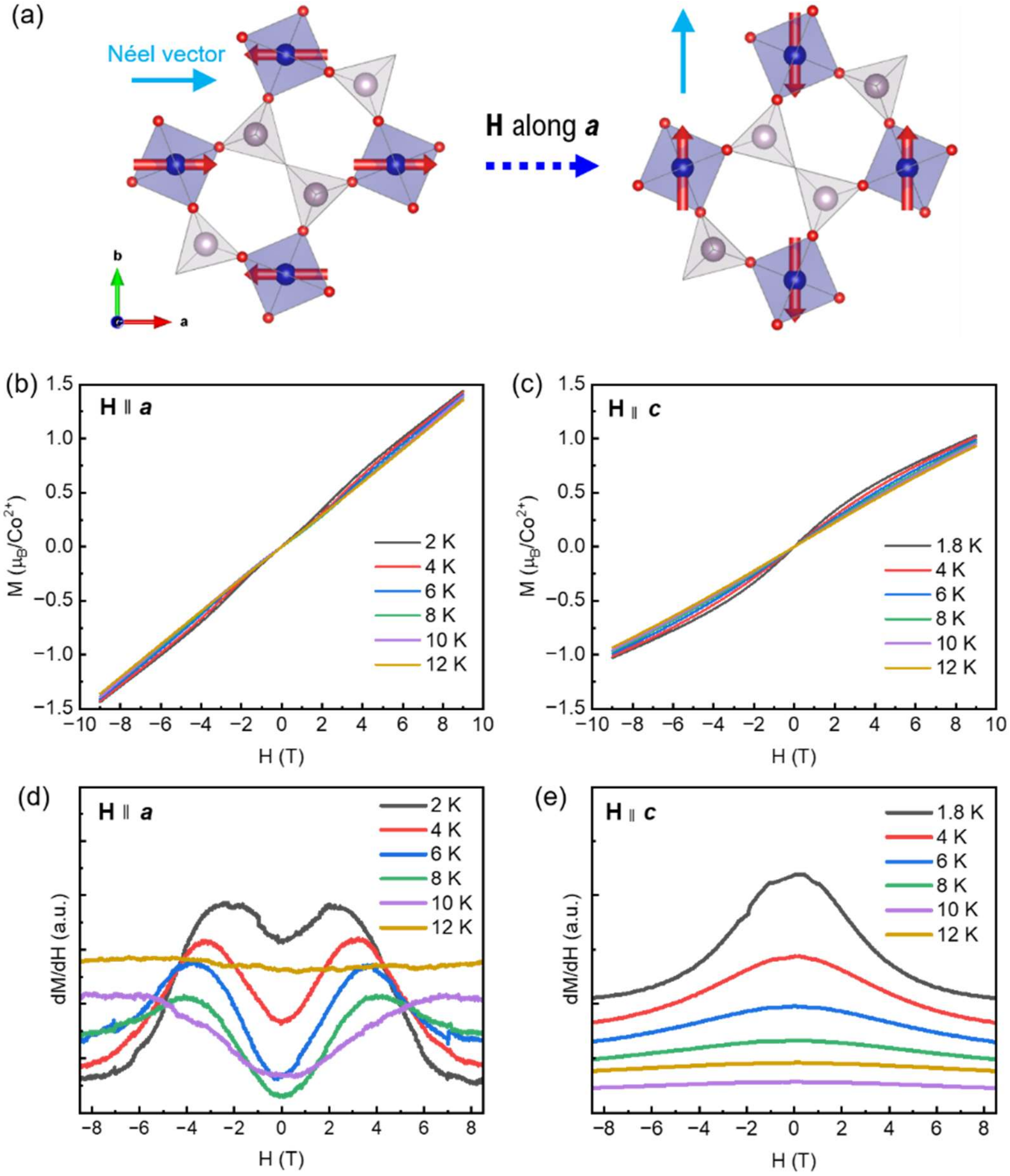

**Figure 2. Field-induced 90° antiferromagnetic domain switching.** (a) Schematic illustration of the magnetic-field-induced 90° reorientation of the Néel vector $\mathbf{L}$, favoring AFM domains with Néel vectors perpendicular to the applied field along the $a$ axis. (b,c) Isothermal magnetization curves measured at different temperatures with magnetic field applied along the $a$ and $c$ axes, respectively. (d,e) Corresponding field derivatives, $\mathrm{d}M/\mathrm{d}H$, of the magnetization curves in (b) and (c). The pronounced anomalies for $\mathbf{H} \parallel \boldsymbol{a}$, which are absent for $\mathbf{H} \parallel \boldsymbol{c}$, indicate a field-induced reconfiguration of AFM domains associated with the in-plane magnetic anisotropy.

## c. Neutron diffraction reveals field-driven antiferromagnetic domain repopulation

To further validate that the field-induced anomalies in Fig. 2(b, d) correspond to 90° switching of AFM domains, field-dependent single-crystal neutron diffraction measurements were performed with the magnetic field applied along the $a$ axis. The (0, 1, 1) and (1, 0, 1) magnetic Bragg reflections were selected to probe the response of the AFM domain populations. As shown in Figs. 3(a) and 3(b), applying a magnetic field of 3.6 T along the $a$ axis suppresses the intensity of the (0, 1, 1) reflection but enhances the (1, 0, 1) intensity. This contrasting field dependence demonstrates that the magnetic field selectively stabilizes different AFM domain orientations depending on its crystallographic orientation. The field evolution is further illustrated in Fig. 3(c), where the intensities of the (0, 1, 1) and (1, 0, 1) reflections exhibit complementary changes under $\mathbf{H} \parallel \mathbf{a}$, reaching approximately 60% and 140% of their zero-field values, respectively, at 3.6 T. These results provide direct evidence for a magnetic-field-induced redistribution of AFM domain populations, consistent with a 90° reorientation of the Néel vector rather than a conventional spin-flop transition. To quantify this redistribution, we extracted the volume fractions of the two domains, $c_a$ ($\mathbf{L} \parallel \pm\mathbf{a}$) and $c_b$ ($\mathbf{L} \parallel \pm\mathbf{b}$), from the field-dependent intensities of the (1, 0, 1) and (0, 1, 1) reflections, using magnetic and nuclear structure factors calculated from the refined magnetic structure (see SI Note 1 for details of the model). As shown in Fig. S5, assuming equal domain populations at zero field, $c_a$ decreases progressively from 0.50 at zero field to 0.03(2) at 3.6 T, indicating that nearly the entire sample is converted into Domain B, with the Néel vector perpendicular to the applied field. Half of the initial Domain A population has been converted at approximately 1.9 T, coinciding with the $\mathrm{d}M/\mathrm{d}H$ anomalies in Fig. 2(d). This agreement supports a picture in which each region of the sample undergoes a spin-flop-like 90° switching at a local critical field, while the distribution of these critical fields broadens the response into a gradual redistribution of domain populations. After removing the magnetic field, the relative intensity of the (0, 1, 1) reflection recovered to $0.9779 \pm 0.0435$, consistent with its initial zero-field value of 1 within experimental uncertainty, further supporting the reversible redistribution of AFM domains.

The temperature dependence of the (0, 1, 1) magnetic Bragg peak intensity was also measured to characterize the onset of long-range AFM order, as shown in Fig. 3(d). The intensity decreases continuously upon warming and approaches the background level near 10 K. The data near the ordering temperature were fitted using the power-law expression $I(T) = I_0 + A\left(1 - \frac{T}{T_N}\right)^{2\beta}$, where $I_0$ is the background intensity and $\beta$ is the critical exponent of the magnetic order parameter. The fit yields $T_N = 10.226(24)$ K and $\beta = 0.250(25)$. Notably, the extracted exponent is smaller than those expected for conventional three-dimensional magnetic universality classes, such as the 3D Heisenberg ($\beta \approx 0.365$) and 3D Ising ($\beta \approx 0.326$) models. Instead, the value lies within the ‘universal window’ for two-dimensional magnets [31], close to the finite-size 2D XY value $\beta \approx 0.231$ [32,33]. This suggests quasi-two-dimensional correlations within the Co layers, with weak interlayer coupling, consistent with easy-plane spins subject to a weak fourfold in-plane anisotropy. The extracted transition temperature also agrees well with the magnetic susceptibility and heat capacity measurements (Figs. 1(d) and S2), confirming the establishment of long-range AFM order below approximately 10 K.

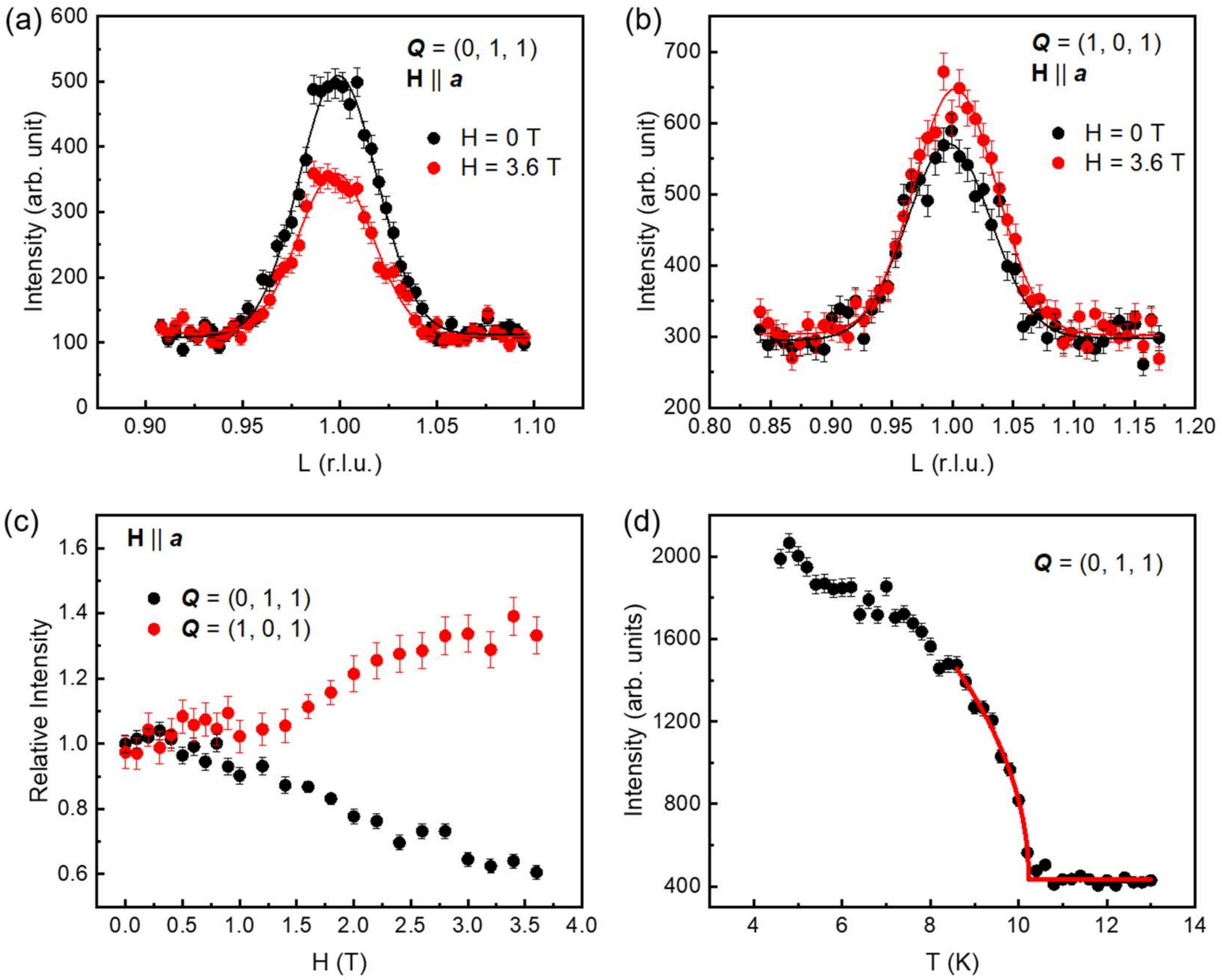

**Figure 3. Neutron diffraction evidence for magnetic-field-induced AFM domain switching.** (a, b) Neutron diffraction intensity profiles at 5 K along $(0, 1, L)$ and $(1, 0, L)$ measured at 0 and 3.6 T with the magnetic field applied along the $a$ axis, respectively. The opposite intensity changes of the two reflections indicate a redistribution of AFM domain populations. (c) magnetic-field dependence of the integrated intensities at 5 K of the (0, 1, 1) and (1, 0, 1) reflections with field along the $a$ axis. (d) Temperature dependence of the (0, 1, 1) magnetic Bragg peak intensity at zero field. The solid line represents a power-law fit to the magnetic order parameter from 8.5 K.

## d. Local-moment spin Hamiltonian for field-driven domain selection

We now introduce and discuss a minimal local-moment model that describes the experimentally observed ground state and captures its evolution under an applied magnetic field. The observed AFM ground state, characterized by fourfold in-plane anisotropy, together with the extracted critical exponent, suggests that the magnetic behavior of $K_2CoP_2O_7$ is governed by a quasi-two-dimensional XY model with fourfold in-plane anisotropy [34]. Low-temperature magnetization and susceptibility measurements of $K_2CoP_2O_7$ with $\mathbf{H} \parallel \boldsymbol{a}$ reveal two distinct field regimes. At low fields, $M(H)$ increases faster than linearly (or approximately linearly at 2 K), with $\mathrm{d}M/\mathrm{d}H$ increasing (remaining constant) as a function of $H$. Above a temperature-dependent crossover field $H^*(T)$, $M(H)$ grows more slowly with field, accompanied by a decrease in $\mathrm{d}M/\mathrm{d}H$. The magnetic moments remain far from saturation even at the highest applied fields. A minimal symmetry-allowed local-moment Hamiltonian that can capture this behavior is given by

$$
\begin{aligned}
\mathcal{H} = {} & J_{AFM} \sum_{\langle i,j \rangle} \mathbf{S}_i \cdot \mathbf{S}_j + K_{biq} \sum_{\langle i,j \rangle} \left( \mathbf{S}_i \cdot \mathbf{S}_j \right)^2 + K_\perp \sum_i (S_i^z)^2 + K_4 \sum_i \left[ (S_i^x)^4 + \left( S_i^y \right)^4 \right] \\
& - g\mu_B \sum_i \mathbf{H} \cdot \mathbf{S}_i \; ,
\end{aligned}
$$

where $i$ and $j$ label spin sites, and $\langle i, j \rangle$ denotes nearest-neighbor spin pairs. Here, the antiferromagnetic exchange interaction $J_{AFM} > 0$ between neighboring Co moments stabilizes the AFM state, the easy-plane anisotropy $K_\perp > 0$ confines the magnetic moments to the *ab* plane, the fourfold easy-axis in-plane anisotropy $K_4 < 0$ selects the equivalent crystallographic *a* and *b* axes as easy directions, and the small biquadratic coupling $K_{biq} > 0$ penalizes collinear spin configurations, the necessity of which will be explained later. The final term describes the Zeeman interaction of the spins with the applied magnetic field $\mathbf{H}$.

In zero field, the ground state is a collinear antiferromagnet with two rotation-related and time-reversal degenerate domain pairs, A ($\mathbf{L} \parallel \pm \boldsymbol{a}$) and B ($\mathbf{L} \parallel \pm \boldsymbol{b}$), as given by the Néel vector $\mathbf{L}$. A magnetic field applied along an arbitrary in-plane direction generally lifts the degeneracy between A and B domains. To solve the model, we assume a uniform two-sublattice ansatz, $\mathbf{S}_i = \mathbf{S}_A$ for all sites $i$ on sublattice A and $\mathbf{S}_i = \mathbf{S}_B$ for all sites on sublattice B, and treat the spins as classical unit vectors confined to the basal plane, which is justified by $K_\perp > 0$ together with the in-plane orientation of the applied magnetic field. The bond coordination number and the spin length are absorbed into the effective parameters $J_{AFM}$, $K_{biq}$, $K_4$ and $g\mu_B$. Each spin configuration is then fully specified by the in-plane angles $\varphi_A$ and $\varphi_B$ of $\mathbf{S}_A$ and $\mathbf{S}_B$, measured from the crystallographic *a* axis. The domain evolution in magnetic field was obtained by continuously sweeping $H$, using each optimized configuration as the initial condition for the next field value. The minimization therefore follows the local-minimum branch continuously connected to the initially selected domain, rather than independently searching for the global energy minimum at each field, thereby allowing metastable configurations to be retained throughout the sweep. Figure 4(a) shows the field evolution of $\varphi_A$ and $\varphi_B$ for $\mathbf{H} \parallel \boldsymbol{a}$.

For a Heisenberg antiferromagnet, a moderate field applied parallel to $\mathbf{L}$ (Domain A) leaves the magnetic configuration unchanged, whereas a perpendicular field (Domain B) tilts the spin configuration and lowers the energy quadratically in $H$. The field therefore, suggested by the model here, favors Domain B, which continuously tilts with increasing field, while Domain A remains trapped in its local minimum ($\varphi_A = 0°$ and $\varphi_B = 180°$). At a critical field, Domain A abruptly switches to the lower-energy Domain B, resulting in a characteristic spin-flop-like transition, as shown in Fig. 4(a), accompanied by a divergent $\delta$ peak (not shown; appears at the position of the dashed line) in $\mathrm{d}M/\mathrm{d}H$ from the discontinuous jump of $M$ at the field where Domain A becomes locally unstable. This sharp feature is not expected to be resolved experimentally in a magnetic-field sweep, since the model treats each domain as uniform at zero temperature and places the spin flop at the instability field of the collinear state. In a real crystal, demagnetizing fields, local strain, and defects distribute the spin-flop field over a finite range, and at finite temperature the metastable collinear state can relax by thermal activation over the anisotropy barrier before the instability field is reached. These effects smear the jump in $M$ into a gradual change. In addition, the field-induced domain repopulation discussed below transfers weight from Domain A to Domain B, reducing the magnitude of the jump.

In the absence of biquadratic coupling ($K_{biq} = 0$), as shown in Fig. S7, the magnetization of each domain grows at least linearly with the applied field strength $H$. This behavior is inconsistent with the experimental measurements, even when accounting for field-induced domain repopulation from an initially assumed equal population of A and B domains. Including a small positive biquadratic coupling ($K_{\text{biq}} \gtrsim |K_4|$) causes total $\mathrm{d}M/\mathrm{d}H$ to decrease with increasing field within each of the two qualitatively distinct regimes separated by $H^*(T)$, as shown in Fig. 4(b). The shaded regions in Fig. 4 denote the higher-field range beyond the experimentally measured fields considered in this work, corresponding to the fully saturated spin configuration. The effective positive biquadratic coupling $K_{\text{biq}} > 0$ can arise from several mechanisms, including quenched disorder: random variations of the bilinear exchange, for example due to vacancies or bond disorder, generate an effective biquadratic term that favors perpendicular spin alignment, *i.e.*, $K_{\text{biq}} > 0$ [35,36], whereas thermal and quantum fluctuations in frustrated magnets generate the opposite sign and favor collinear states (order by disorder) [36].

So far, we have assumed equal populations of Domains A and B, independent of field. We now additionally account, phenomenologically, for field-induced domain repopulation. Since Domain B ($\mathbf{L} \perp \mathbf{H}$) is energetically favored in an applied field, we allow its population to grow at the expense of Domain A. For simplicity, we take the lowest-order, linear dependence, $N_{\text{B}}(H) = N_{\text{B}}^0 + \lambda H$ with $N_{\text{B}}^0 = 1/2$, capped at $N_{\text{B}} = 1$, and $N_A(H) = 1 - N_B(H)$. The resulting $M(H)$ and $\mathrm{d}M/\mathrm{d}H$ for a slow growth of the Domain-B population are shown in Fig. 4(c). They reproduce the main experimental features and do so for a range of $\lambda$: a faster-than-linear increase of $M(H)$, with increasing $\mathrm{d}M/\mathrm{d}H$, at low fields; a crossover at $H^*$, above which $M(H)$ grows more slowly and $\mathrm{d}M/\mathrm{d}H$ decreases; and a magnetization that remains far from saturation throughout the experimentally accessible field range. At the spin flop of the remaining Domain-A fraction, the model yields a jump in $M$ and hence a $\delta$-function divergence in $\mathrm{d}M/\mathrm{d}H$ (Fig. 4(b, c) vertical dashed lines). In a real crystal this sharp feature is expected to be smoothed out, for the reasons discussed above. These results provide a framework for understanding the field-induced 90° switching of AFM domains, highlighting the combined roles of magnetic anisotropy and domain redistribution in the macroscopic magnetization response.

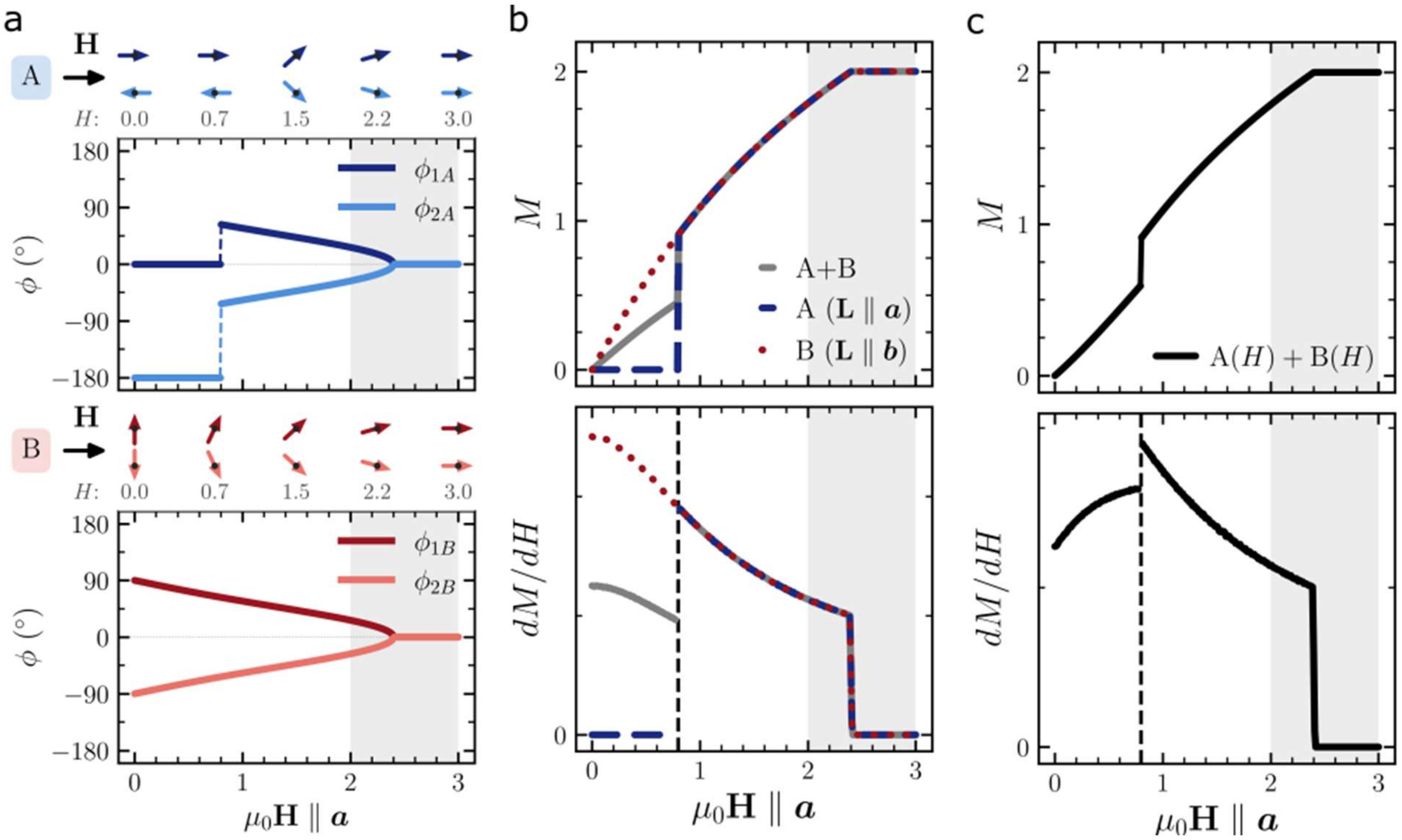

**Figure 4. Theoretical modeling of the observed AFM domain switching.** (a) Evolution of A and B magnetic domains under an applied field $\mathbf{H} \parallel \boldsymbol{a}$. The top and bottom panels show Domains A and B, respectively, represented by the in-plane angles $\varphi_A$ (blue) and $\varphi_B$ (red) of the two sublattice spins $\mathbf{S}_A$ and $\mathbf{S}_B$, measured from the crystallographic $a$ axis. Insets illustrate representative spin configurations at selected fields. (b, c) Corresponding magnetization $M$ and differential susceptibility $\mathrm{d}M/\mathrm{d}H$ as functions of the applied field $\mathbf{H} \parallel \boldsymbol{a}$ for Domains A (blue), B (red), and the total response (gray). Panel (b) assumes equal, field-independent domain populations, $N_A^0 = N_B^0 = 0.5$, whereas panel (c) incorporates field-dependent growth of Domain B, $N_B(H) = N_B^0 + \lambda H$, with $\lambda = 0.2$. All panels are calculated using $J_{AFM} = 1.0$, $K_4 = -0.1$, $K_{biq} = 0.2$, and $g\mu_B = 1.0$. The shaded regions in all panels denote the higher-field range beyond the experimentally measured fields considered in this work, approaching the fully saturated spin configuration.

### e. Magnetoelectric control of the AFM domains

AFM order can couple to external fields and other physical degrees of freedom, providing practical routes to detect and manipulate AFM domains. For example, the Dzyaloshinskii-Moriya interaction or surface uncompensated spins can generate a weak ferromagnetic moment and induce measurable responses such as magnetic force or optical signals [15,37]. More recently, altermagnetism has emerged as a distinct form of compensated magnetic order characterized by non-relativistic spin splitting of the electronic bands. In those systems, spin–orbit coupling can enable additional coupling channels for the AFM order, including to a net ferromagnetic moment, strain via the (inverse) piezomagnetic effect, and to magnon chirality [20,38-42].

The magnetic symmetry of $K_2CoP_2O_7$ is described by the magnetic point group $m'mm$. Although the lattice itself is centrosymmetric, the AFM order breaks both spatial inversion and time-reversal symmetries individually, while preserving their combination, *i.e.*, the conservation of $PT$ symmetry, which permits linear magnetoelectric coupling and an electrical readout of the magnetic domain states. Fig. 5(a) shows clear peaks at $T_N$ in the dielectric constant along the $c$ axis when a magnetic field is applied along the $a$ axis. The absence of this anomaly at zero field, together with its systematic enhancement with increasing field, indicates a magnetoelectric effect in which the applied magnetic field couples to and distorts the lattice. Fig. 5(b) presents the dielectric constant along the $c$ axis as a function of magnetic field ($\mathbf{H} \parallel \boldsymbol{a}$) at 2 K. The distinct plateau values corresponding to the multiple and single Néel-vector axis states demonstrate the feasibility of electrically reading out different antiferromagnetic domain configurations. This observation can be understood as a consequence of magnetic-field-induced redistribution of AFM domain populations in conjunction with off-diagonal magnetoelectric coupling. At zero field, the system is in a multidomain state with Néel vectors distributed along $\pm\boldsymbol{a}$ and $\pm\boldsymbol{b}$. Such a multidomain configuration may exhibit enhanced dielectric polarizability due to the additional response associated with domain redistribution and domain-wall motion. As the magnetic field along the $a$ axis is increased, domains with Néel vectors along $\pm\boldsymbol{b}$ become energetically favored, progressively suppressing the multidomain configuration and its associated dielectric contributions. Consequently, the effective dielectric susceptibility decreases, consistent with the observed reduction in the dielectric constant at high fields. The dielectric response is symmetric with respect to $+\mathbf{H}$ and $-\mathbf{H}$, and no hysteresis is observed, consistent with the neutron diffraction results in Fig. 3. This indicates that although a magnetic field along $a$ can transiently favor domains with Néel vectors along $\pm\boldsymbol{b}$, the system relaxes back to the multidomain state once the field is removed, as discussed in more detail below. Figs. S4(b) and S4(c) show the dielectric response at various temperatures. The dielectric plateau disappears above $T_N$, further supporting its origin in AFM domain redistribution.

The dielectric anomaly reflects enhanced polarization fluctuations near the magnetic transition, providing evidence for underlying magnetoelectric coupling. However, whether a macroscopic magnetoelectric effect can be observed depends critically on the magnetic domain configuration. Even if each domain develops a finite polarization, the net response vanishes when the domain contributions cancel. It has been established above that a magnetic field selects domains whose Néel vectors are perpendicular to the field, while the toroidal moment of each domain is also perpendicular to the Néel vector. Therefore, as illustrated in Fig. 6(a-e), for $\mathbf{H} \parallel [100]$, the selected domains have toroidal moments parallel to the magnetic field, resulting in no net polarization. In contrast, for $\mathbf{H} \parallel [110]$, the magnetic field alone does not lift the domain degeneracy. During magnetoelectric cooling, however, the simultaneous application of electric and magnetic fields selects the two domains whose toroidal moments have components parallel to $\mathbf{E} \times \mathbf{H}$, producing a net toroidal moment and, consequently, a measurable magnetoelectric response [43,44]. The experimental results are fully consistent with the domain analysis. As shown in Fig. 6(f), the magnetoelectric current is negligible for $\mathbf{H} \parallel [100]$ but becomes pronounced for $\mathbf{H} \parallel [110]$, consistent with the pyroelectric responses measured under a 9 T magnetic field along these two directions, as shown in Fig. S6(b). At high fields, the response is nearly field independent, consistent with a linear magnetoelectric effect. The drop below 2 T may reflect a crossover from a single time-reversal domain state to a multiple time-reversal domain state, i.e., the poled toroidal domain configuration is stabilized at high fields by the coupling between $\mathbf{T}$ and $\mathbf{P} \times \mathbf{H}$, which weakens with decreasing field, allowing opposite time-reversal domains to reemerge. The temperature dependence of the magnetoelectric current, measured as the pyroelectric current, is shown in Fig. 6(g). The well-defined single peak indicates that cooling the crystal under $\mathbf{H} \parallel [110]$ and $\mathbf{E} \parallel [001]$ effectively lifts the degeneracy between time-reversal AFM domains. Integrating the pyroelectric current yields the electric polarization shown in Fig. 6(h). At 9 T, the polarization reaches approximately 50 $\mu C/m^2$, corresponding to a linear magnetoelectric coefficient of ~7 ps/m, nearly twice the maximum value reported in $Cr_2O_3$ [45]. The polarization values obtained by integrating $J_c(H)$ and $J_c(T)$ are also consistent, as shown in Fig. S6(a).

We next turn to the ferroic character of the AFM order. Unlike the field-induced toroidal response reported for $Cr_2O_3$ in its spin-flop phase [45], the AFM ground state in $K_2CoP_2O_7$ carries a ferro-toroidal moment $\mathbf{T} = \sum_i \boldsymbol{r}_i \times \boldsymbol{m}_i$, which gives rise to off-diagonal linear magnetoelectricity [23,46,47]. In particular, the magnetic point group $m'mm$ allows a magnetic toroidal dipole moment along the $m'$ direction. Another way to see this is by considering the nature of the magnetic order parameter's irrep: $m\Gamma_5^-$ is a 2D vector that is odd under both inversion and time-reversal, and hence it corresponds to a ferroically ordered magneto-toroidal dipole. Accounting for the interchange of the $a$ and $b$ axes between the standard and crystallographic settings, this corresponds to a toroidal moment along $b$ for domains with spins aligned along $a$. The origin of this toroidal moment along the $b$ axis can be understood as follows. As shown in Fig. 5(c), the $Co^{2+}$ magnetic lattice itself forms a collinear arrangement with equal spacing between neighboring ions. This spin-only configuration does not produce a net toroidal moment, because different choices of spin dimers yield equal magnitudes but opposite toroidal contributions, resulting in cancellation. A common route to generate a finite toroidal moment is structural dimerization, which makes inequivalent spin pairs and removes this cancellation. However, this mechanism does not apply here, as neutron diffraction shows no detectable change in the Co atomic positions upon magnetic ordering. Instead, the emergence of the toroidal moment is likely associated with the oxygen environment. The related experimentally established toroidicity in the collinear $Co^{2+}$ antiferromagnet $CoTe_6O_{13}$ illustrates how crystallographic symmetry and the local coordination environment can enable a large off-diagonal magnetoelectric response [47]. As illustrated in the right panel of Fig. 5(c), the surrounding oxygen tetrahedra do not obey simple translational symmetry between neighboring Co sites. When the oxygen sublattice is taken into account, the periodicity along the $c$ axis is effectively doubled. Consequently, the spin pairs highlighted by the red and blue dashed squares become inequivalent, allowing a nonzero toroidal moment by symmetry. Importantly, this toroidal moment does not originate from the spin configuration alone but is enabled by the asymmetric oxygen coordination. For the Co spins to couple to this inversion-breaking environment and produce a sizable response, spin–orbit coupling is required. This is supported by the Curie-Weiss analysis, where the effective magnetic moment of $Co^{2+}$ significantly exceeds the spin-only value, indicating a substantial orbital contribution. Such spin-orbit coupling links the toroidal moment to the lattice, enabling pronounced physical responses, including the observed off-diagonal linear magnetoelectric effect. [22,23,48,49]

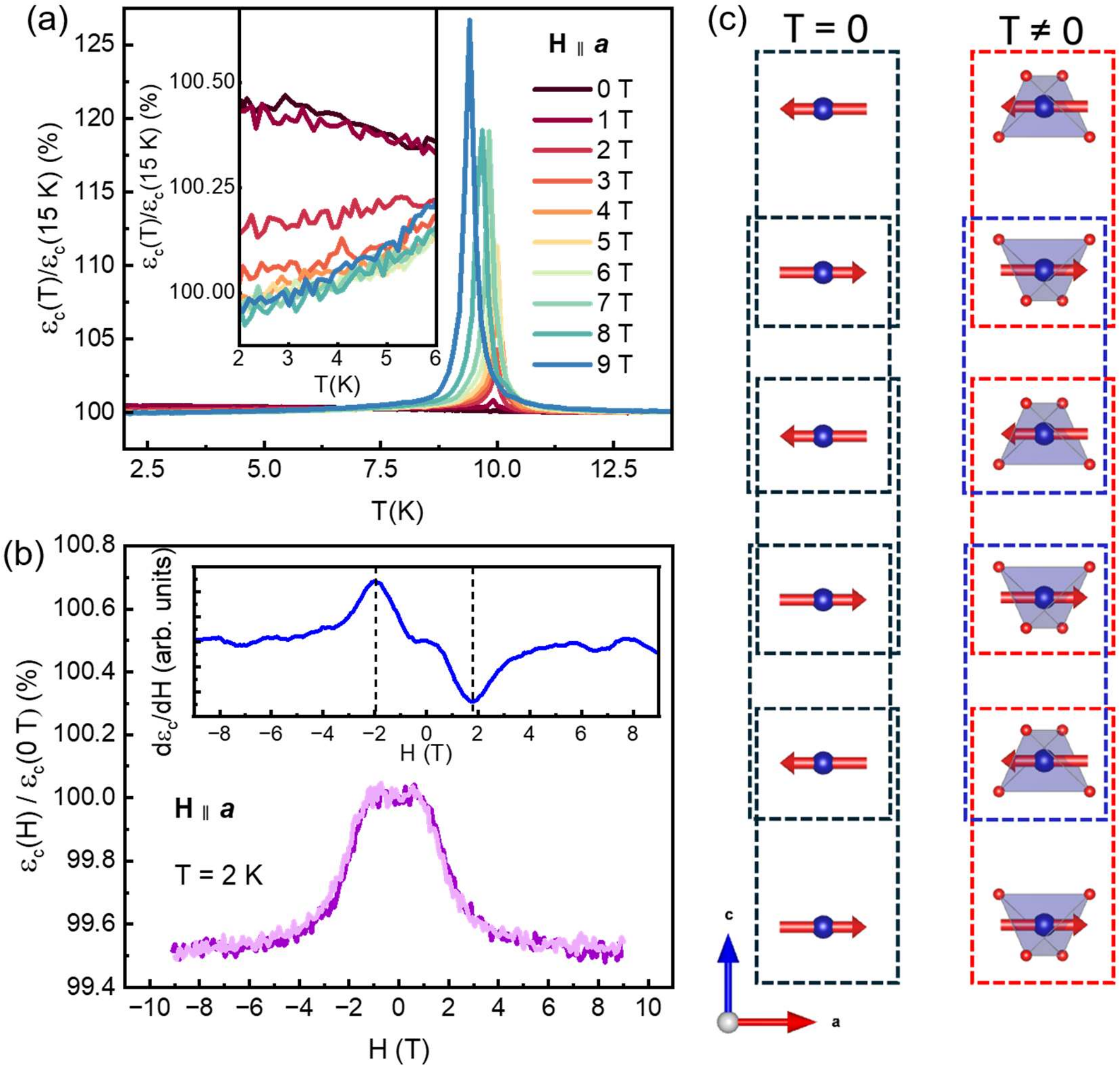

**Figure 5. Electrical readout and microscopic origin of toroidal moments.** (a) Temperature dependence of the dielectric constant under magnetic fields applied along ***a***. The inset shows an enlarged view of the low-temperature regime. (b) Magnetic-field dependence of the dielectric

constant at 2 K for $\mathbf{H} \parallel \boldsymbol{a}$, with the purple and light-purple curves representing the ascending and descending field sweeps, respectively. The inset shows the corresponding $d\varepsilon/dH$. (c) Schematic illustration of the collinear antiferromagnetic spin chains along the *c* axis and the associated toroidal moments generated by the $CoO_4$ tetrahedra.

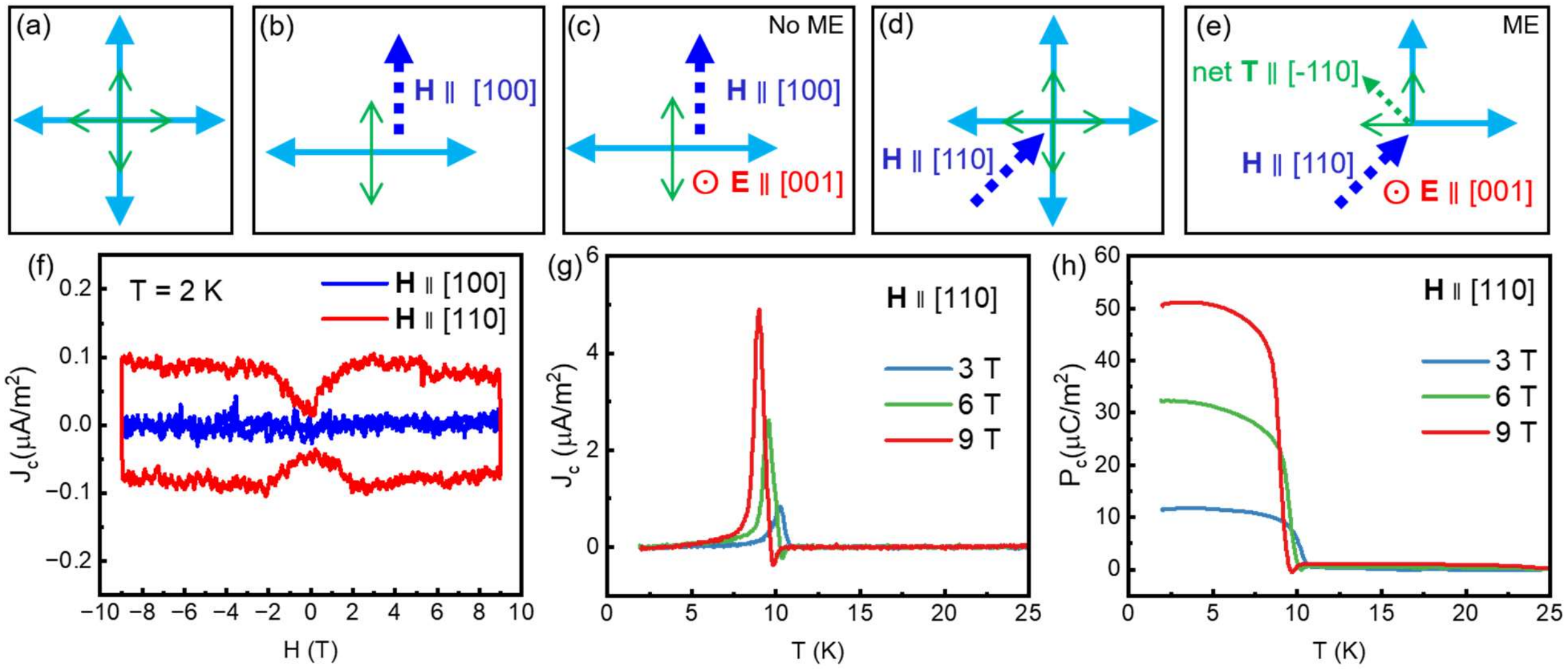

**Figure 6. Directional control of magnetoelectricity through antiferromagnetic domain selection.** (a-e) Schematic illustration of the domain configurations under different magnetic- and electric-field cooling conditions, showing why a magnetic field applied along [100] does not produce a net magnetoelectric response, whereas a field along [110] induces a finite magnetoelectric effect. Panel (a) is for the zero-field state. Dashed blue arrows denote magnetic field, light blue arrows the Néel vector, green arrows the toroidal moment, and red arrows the electric field. (f) Magnetoelectric current measured at 2 K with magnetic fields applied along [100] and [110]. (g) Pyroelectric current measured under different magnetic fields applied along [110]. (h) Temperature dependence of the electric polarization obtained by integrating the pyroelectric current in (g).

## Discussion and Outlook

The absence of hysteresis in both dielectric and neutron measurements provides important insight into the nature of the domain switching in $K_2CoP_2O_7$. Although a magnetic field applied along the *a* axis can transiently favor domains with Néel vectors perpendicular to the field, the system consistently relaxes back to a multidomain state once the field is removed. This behavior indicates that the field-induced state is not metastable, but rather results from a reversible redistribution of domain populations. Because $PT$ symmetry in $m'mm$ forbids a spontaneous polarization, electrostatic contributions vanish at zero field and cannot provide this restoring force. Such behavior closely resembles ferroelastic twinning at tetragonal-to-orthorhombic transitions, for example, where multiple domain variants remain energetically degenerate and are governed by elastic compatibility where, through the magnetoelastic coupling associated with each domain, a multidomain configuration becomes energetically favorable [50,51]. Although neutron diffraction reveals no detectable change in the Co positions upon magnetic ordering, the associated spontaneous strain need not be large to govern the domain equilibrium, since even a small elastic incompatibility energy can outweigh the weak driving forces acting at zero field. The restoration of a multidomain configuration at zero field may reflect a balance among magnetic anisotropy, domain-wall energies, and magnetoelastic interactions; their relative contributions remain to be established.

Beyond domain switching, the magnetic field here also provides a means of tuning the lattice magnetic toroidal moment, and thus magnetoelectric effect. As discussed above, domains with Néel vectors perpendicular to the applied field host toroidal moments parallel to the field direction. Therefore, a magnetic field effectively selects domains with toroidal moments aligned along the field, leading to a field-controlled toroidal texture. The coexistence of a magnetic field and a parallel toroidal moment may provide a route to magnetic-chirality-related responses. However, a magnetic field alone does not lift the degeneracy between the two $180^\circ$ time-reversal-related AFM domains with opposite toroidal moments ($\pm\mathbf{T}$), precluding complete domain selection solely by magnetic means. Aside from applying an additional transverse electric field, as discussed above, these chiral domains may be resolved in future experiments using probes sensitive to chirality, such as optical rotation or second-harmonic generation [46,52-54].

The pronounced magnetoelectric coupling observed in $K_2CoP_2O_7$ further motivated us to investigate its possible connection to spin-lattice interactions through magneto-Raman spectroscopy. However, no detectable changes in the Raman spectra were observed either across the antiferromagnetic transition at $T_N$ or under applied magnetic fields (Fig. S8), suggesting weak spin-phonon coupling. To understand this behavior, we performed DFT calculations of the zone-center phonon spectra for the ferromagnetic and experimentally determined AFM spin configurations, including spin–orbit coupling within a noncollinear magnetic formalism. The calculated phonon frequencies exhibit negligible differences between the two magnetic configurations, with a maximum shift of less than 0.5 $cm^{-1}$ (Fig. S9), consistent with the absence of measurable magneto-Raman anomalies. Together, these experimental and theoretical results suggest that exchange striction plays a limited role in the observed magnetoelectric response, pointing instead toward a predominantly SOC-mediated mechanism associated with the local $CoO_4$ tetrahedral environment, consistent with the symmetry-allowed toroidal moment illustrated in Fig. 5(c).

Finally, we comment on the potential relevance of this system to altermagnetism. The Cairo lattice has been widely discussed as a prototypical platform for altermagnetic order, although most studies remained theoretical [55]. In $K_2CoP_2O_7$, we point out that each individual Co-P layer realizes a single-layer altermagnet: the magnetic structure within a layer satisfies the symmetry conditions for altermagnetism and can, in principle, host non-relativistic spin splitting. However, the magnetic structure of adjacent layers is related by time-reversal symmetry, leading to cancellation of the altermagnetic order parameter in the bulk. As a result, the three-dimensional crystal does not exhibit bulk altermagnetism. This layered cancellation suggests a natural route to realizing altermagnetism in this material. If the system is thinned down to a monolayer or an odd number of layers in the very thin limit, the interlayer cancellation would be removed, and a net altermagnetic state should emerge as predicted theoretically in different compounds [56,57]. Given the quasi-two-dimensional nature of the structure, such exfoliation appears feasible. This provides a promising pathway toward experimental realization of Cairo-lattice-based altermagnets and exploring their predicted magnetic and spectroscopic signatures.

In summary, $K_2CoP_2O_7$ provides a clean platform for realizing magnetic-field-driven $90^\circ$ switching of AFM domains, where the degeneracy between Néel vectors along the $a$ and $b$ axes is lifted without a metamagnetic transition. The reversible nature of the switching, together with the absence of hysteresis, reflects the competition between magnetic anisotropy, magnetoelectric, and elastic energies. The associated redistribution of domains, coupled with the symmetry-allowed toroidal moment, gives rise to measurable dielectric and magnetoelectric responses, establishing a direct link between AFM domain control and macroscopic physical observables. More broadly, the methodology established here can be readily extended to investigate domain switching in collinear antiferromagnets with multiple symmetry-equivalent Néel vector orientations, such as $BaNi_2(PO_4)_2$ and $BaNi_2(AsO_4)_2$ [58-60]. In particular, understanding the role of elastic energy in stabilizing and redistributing AFM domains may open new opportunities for magneto-mechanical domain engineering, enabling the manipulation of antiferromagnetic domain states through coupled magnetic and mechanical degrees of freedom.

## Acknowledgement

J.P., A.-M. N., P.J., C.L., T.B., and X.X. were supported by the U.S. Department of Energy (DOE) through the University of Minnesota Center for Quantum Materials under Grant No. DE-SC-0016371. The single-crystal neutron diffraction experiment was performed at DEMAND, HFIR, ORNL, under proposal IPTS-36388. Work at The University of Texas at Austin was supported by the Air Force Office of Scientific Research under Young Investigator Program award FA9550-24-1-0097 (S.Z. for data collection and analysis), the United States Army Research Office under grant W911NF-26-1-A174 (S.J. for data collection), the Robert A. Welch Foundation under grant F-2092-20250403 (F.Y.G. for setup construction), and the National Science Foundation under the CAREER award 2441874 (E.B. for supervision). Part of the experiments was performed at the user facility supported by the National Science Foundation through the Center for Dynamics and Control of Materials under cooperative agreement number DMR-2308817.

## Supplementary Information

Supplementary Information accompanies this manuscript.

## Data Availability

The data supporting the findings of this study are available within the Article, its Supplementary Information, and the accompanying Source Data file. Source data are provided with this paper.

## Competing Interests

The authors declare no competing interests.

## Author Contributions

X.X. conceived and supervised the project. J.P. grew the single crystals and performed the magnetic, dielectric, and magnetoelectric measurements with assistance from S.L. and X.X. J.P. and Y.H. performed the neutron diffraction experiments and analyzed the data. A.-M.N. performed the theoretical modeling and density functional theory calculations under the supervision of T.B. P.J. performed the thermodynamic measurements and analysis under the supervision of C.L. S.Z., S.J., and F.Y.G. performed the Raman spectroscopy measurements under the supervision of E.B. J.P., A.-M.N., S.Z., E.B., C.L., T.B., Y.H., and X.X. wrote the manuscript with input from all authors. All authors discussed the results and commented on the manuscript.

# References

1 Jungwirth, T. Antiferromagnetic spintronics. *Nature Nanotechnology* **11**, 231-241 (2016). https://doi.org/10.1038/nnano.2016.18

2 Gomonay, O., Jungwirth, T. & Sinova, J. Concepts of antiferromagnetic spintronics. *physica status solidi (RRL) - Rapid Research Letters* **11**, 1700022 (2017). https://doi.org/10.1002/pssr.201700022

3 Baltz, V. Antiferromagnetic spintronics. *Reviews of Modern Physics* **90**, 015005 (2018). https://doi.org/10.1103/RevModPhys.90.015005

4 Jungwirth, T. The multiple directions of antiferromagnetic spintronics. *Nature Physics* **14**, 200-203 (2018). https://doi.org/10.1038/s41567-018-0063-6

5 Cheong, S.-W., Fiebig, M., Wu, W., Chapon, L. & Kiryukhin, V. Seeing is believing: visualization of antiferromagnetic domains. *npj Quantum Materials* **5**, 3 (2020). https://doi.org/10.1038/s41535-019-0204-x

6 Toyoda, S. *et al.* All-optical control of antiferromagnetic domains via an inverse optical magnetoelectric effect. *Nature Materials* **25**, 1572-1579 (2026). https://doi.org/10.1038/s41563-026-02608-4

7 Van Aken, B. B., Rivera, J. P., Schmid, H. & Fiebig, M. Observation of ferrotoroidic domains. *Nature* **449**, 702-705 (2007). https://doi.org/10.1038/nature06139

8 Schlauderer, S. *et al.* Temporal and spectral fingerprints of ultrafast all-coherent spin switching. *Nature* **569**, 383-387 (2019). https://doi.org/10.1038/s41586-019-1174-7

9 Qureshi, N. *et al.* Toroidicity as a route towards non-volatile quaternary memory in antiferromagnets. *Nature Communications* **17**, 4033 (2026). https://doi.org/10.1038/s41467-026-70767-8

10 Liu, C. *et al.* Robust axion insulator and Chern insulator phases in a two-dimensional antiferromagnetic topological insulator. *Nature Materials* **19**, 522-527 (2020). https://doi.org/10.1038/s41563-019-0573-3

11 Riberolles, S. X. M. *et al.* *Symmetry tuning topological states of the axion insulator candidate EuIn2As2 by its noncollinear magnetic order* (arXiv, 2025). https://arxiv.org/abs/2505.22796

12 Zhao, T. Electrical control of antiferromagnetic domains in multiferroic BiFeO3 films at room temperature. *Nature Materials* **5**, 823-829 (2006). https://doi.org/10.1038/nmat1731

13 Borisov, P. Magnetoelectric switching of exchange bias. *Physical Review Letters* **94**, 117203 (2005). https://doi.org/10.1103/PhysRevLett.94.117203

14 Wu, N. Imaging and control of surface magnetization domains in a magnetoelectric antiferromagnet. *Physical Review Letters* **106**, 087202 (2011). https://doi.org/10.1103/PhysRevLett.106.087202

15 Du, K. *et al.* Topological surface magnetism and Néel vector control in a magnetoelectric antiferromagnet. *npj Quantum Materials* **8**, 17 (2023). https://doi.org/10.1038/s41535-023-00551-0

16 Yang, J. *et al.* Electric-Field Manipulation of Magnetic Chirality in a Homo-Ferro-Rotational Helimagnet. *Advanced Science* **11**, 2402048 (2024). https://doi.org/10.1002/advs.202402048

17 Wadley, P. Electrical switching of an antiferromagnet. *Science* **351**, 587-590 (2016). https://doi.org/10.1126/science.aab1031

18 Železný, J. Relativistic Néel-order fields induced by electrical current in antiferromagnets. *Physical Review Letters* **113**, 157201 (2014). https://doi.org/10.1103/PhysRevLett.113.157201

19 Jiang, N., Nii, Y., Arisawa, H., Saitoh, E. & Onose, Y. Electric current control of spin helicity in an itinerant helimagnet. *Nature Communications* **11**, 1601 (2020). https://doi.org/10.1038/s41467-020-15380-z

20 Liu, Z. *et al.* Strain-Tunable Anomalous Hall Effect in Hexagonal MnTe. *Physical Review X* **16**, 031033 (2026). https://doi.org/10.1103/589s-s1yy

21 Gomonay, H. V. & Loktev, V. M. Spintronics of antiferromagnetic systems. *Low Temperature Physics* **40**, 17-35 (2014). https://doi.org/10.1063/1.4862467

22 Fiebig, M. Revival of the magnetoelectric effect. *Journal of Physics D: Applied Physics* **38**, R123-R152 (2005). https://doi.org/10.1088/0022-3727/38/8/R01

23 Spaldin, N. A., Fiebig, M. & Mostovoy, M. The toroidal moment in condensed-matter physics and its relation to the magnetoelectric effect. *Journal of Physics: Condensed Matter* **20**, 434203 (2008). https://doi.org/10.1088/0953-8984/20/43/434203

24 Kresse, G. & Furthmüller, J. Efficient iterative schemes for ab initio total-energy calculations using a plane-wave basis set. *Physical Review B* **54**, 11169-11186 (1996). https://doi.org/10.1103/PhysRevB.54.11169

25 Blöchl, P. E. Projector augmented-wave method. *Physical Review B* **50**, 17953-17979 (1994). https://doi.org/10.1103/PhysRevB.50.17953

26 Perdew, J. P. Restoring the density-gradient expansion for exchange in solids and surfaces. *Physical Review Letters* **100**, 136406 (2008). https://doi.org/10.1103/PhysRevLett.100.136406

27 Dudarev, S. L. Electron-energy-loss spectra and the structural stability of nickel oxide: an LSDA+U study. *Physical Review B* **57**, 1505-1509 (1998). https://doi.org/10.1103/PhysRevB.57.1505

28 Qureshi, N. Mag2Pol: a program for the analysis of spherical neutron polarimetry, flipping ratio and integrated intensity data. *Journal of Applied Crystallography* **52**, 175-185 (2019). https://doi.org/10.1107/S1600576718016084

29 Sale, M., Avdeev, M., Mohamed, Z., Ling, C. D. & Barpanda, P. Magnetic structure and properties of centrosymmetric twisted-melilite K2CoP2O7. *Dalton Transactions* **46**, 6409-6416 (2017). https://doi.org/10.1039/C7DT00978J

30 Stokes, H. T., Orden, S. v. & Campbell, B. J. ISOSUBGROUP: an internet tool for generating isotropy subgroups of crystallographic space groups. *Applied Crystallography* **49**, 1849-1853 (2016). https://doi.org/10.1107/S160057671601311X

31 Taroni, A., Bramwell, S. T. & Holdsworth, P. C. W. Universal window for two-dimensional critical exponents. *Journal of Physics: Condensed Matter* **20**, 275233 (2008). https://doi.org/10.1088/0953-8984/20/27/275233

32 Bramwell, S. T. & Holdsworth, P. C. W. Magnetization and universal sub-critical behaviour in two-dimensional XY magnets. *Journal of Physics: Condensed Matter* **5**, L53 (1993). https://doi.org/10.1088/0953-8984/5/4/004

33 Gao, F. Y. *et al.* Six-state clock physics in an atomically thin antiferromagnet. *Nature Materials*, 1-9 (2026). https://doi.org/10.1038/s41563-026-02516-7

34 José, J. V., Kadanoff, L. P., Kirkpatrick, S. & Nelson, D. R. Renormalization, vortices, and symmetry-breaking perturbations in the two-dimensional planar model. *Physical Review B* **16**, 1217-1241 (1977). https://doi.org/10.1103/PhysRevB.16.1217

35 Slonczewski, J. Fluctuation mechanism for biquadratic exchange coupling in magnetic multilayers. *Physical Review Letters* **67**, 3172 (1991). https://doi.org/10.1103/PhysRevLett.67.3172

36 Henley, C. L. Ordering due to disorder in a frustrated vector antiferromagnet. *Physical review letters* **62**, 2056 (1989). https://doi.org/10.1103/PhysRevLett.62.2056

37 Sass, P. M. *et al.* Magnetic imaging of domain walls in the antiferromagnetic topological insulator MnBi2Te4. *Nano letters* **20**, 2609-2614 (2020). https://doi.org/10.1021/acs.nanolett.0c00114

38 Šmejkal, L., Sinova, J. & Jungwirth, T. Emerging research landscape of altermagnetism. *Physical Review X* **12**, 040501 (2022). https://doi.org/10.1103/PhysRevX.12.040501

39 Šmejkal, L., González-Hernández, R., Jungwirth, T. & Sinova, J. Crystal time-reversal symmetry breaking and spontaneous Hall effect in collinear antiferromagnets. *Science Advances* **6**, eaaz8809 (2020). https://doi.org/10.1126/sciadv.aaz8809

40 Krempaský, J. Altermagnetic lifting of Kramers spin degeneracy. *Nature* **626**, 517-522 (2024). https://doi.org/10.1038/s41586-023-06907-7

41 Lee, S. Broken Kramers degeneracy in altermagnetic MnTe. *Physical Review Letters* **132**, 036702 (2024). https://doi.org/10.1103/PhysRevLett.132.036702

42 Liu, Z. *et al.* Observation of Altermagnetic Order Switching in Bulk MnTe by Polarized Neutron Diffraction. *Physical Review Letters* **136**, 256704 (2026). https://doi.org/10.1103/yklc-9n6t

43 Cheong, S. W. & Mostovoy, M. Multiferroics: a magnetic twist for ferroelectricity. *Nature Materials* **6**, 13-20 (2007). https://doi.org/10.1038/nmat1804

44 Tokura, Y., Seki, S. & Nagaosa, N. Multiferroics of spin origin. *Reports on Progress in Physics* **77**, 076501 (2014). https://doi.org/10.1088/0034-4885/77/7/076501

45 Krotov, S. S. Magnetoelectric interactions and induced toroidal ordering in Cr2O3. *Journal of Magnetism and Magnetic Materials* **226-230**, 963-964 (2001). https://doi.org/10.1016/S0304-8853(00)00735-6

46 Cheong, S. W. & Xu, X. Magnetic chirality. *npj Quantum Materials* **7**, 40 (2022). https://doi.org/10.1038/s41535-022-00447-5

47 Xu, X. *et al.* Large off-diagonal magnetoelectricity in a triangular Co2+-based collinear antiferromagnet. *Nature Communications* **14**, 8034 (2023). https://doi.org/10.1038/s41467-023-43858-z

48 Popov, Y. F. Magnetoelectric effect and toroidal ordering in Ga2-xFexO3. *Journal of Experimental and Theoretical Physics* **87**, 146-151 (1998). https://doi.org/10.1134/1.558635

49 Khomskii, D. Classifying multiferroics: mechanisms and effects. *Physics* **2**, 20 (2009). https://doi.org/10.1103/Physics.2.20

50 Gomonay, H. & Loktev, V. M. Magnetostriction and magnetoelastic domains in antiferromagnets. *Journal of Physics: Condensed Matter* **14**, 3959-3971 (2002). https://doi.org/10.1088/0953-8984/14/15/310

51 Roth, W. Neutron and optical studies of domains in NiO. *Journal of Applied Physics* **31**, 2000-2011 (1960). https://doi.org/10.1063/1.1735486

52 Wu, D., Xu, Y., Ye, M. & Duan, W. Spin-chirality-driven second-harmonic generation in two-dimensional magnet CrSBr. *Science Advances* **11**, eadu6562 (2025). https://doi.org/10.1126/sciadv.adu6562

53 Meier, D. *et al.* Observation and Coupling of Domains in a Spin-Spiral Multiferroic. *Physical Review Letters* **102**, 107202 (2009). https://doi.org/10.1103/PhysRevLett.102.107202

54 Gao, F. Y. *et al.* Giant chiral magnetoelectric oscillations in a van der Waals multiferroic. *Nature* **632**, 273-279 (2024). https://doi.org/10.1038/s41586-024-07678-5

55 Li, S., Zhang, Y., Bahri, A., Zhang, X. & Jia, C. Altermagnetism and strain induced altermagnetic transition in Cairo pentagonal monolayer. *npj Quantum Materials* **10**, 83 (2025). https://doi.org/10.1038/s41535-025-00793-0

56 Mazin, I., González-Hernández, R. & Šmejkal, L. *Induced Monolayer Altermagnetism in MnP(S,Se)3 and FeSe* (arXiv, 2023). https://arxiv.org/abs/2309.02355

57 Meier, Q. N., Carta, A., Ederer, C. & Cano, A. Net and Compensated Altermagnetism from Staggered Orbital Order: Layer-Dependent Spin Splitting in Sr(n+1)Cr(n)O(3n+1). *Physical Review Letters* **136**, 116705 (2026). https://doi.org/10.1103/mm8t-82q4

58 Mishra, S., Yanda, P. & Sundaresan, A. Magnetoelectric effect in the honeycomb-lattice antiferromagnet BaNi2(PO4)2. *Physical Review B* **103**, 214443 (2021). https://doi.org/10.1103/PhysRevB.103.214443

59 Regnault, L. P., Henry, J. Y., Rossat-Mignod, J. & De Combarieu, A. Magnetic properties of the layered nickel compounds BaNi2(PO4)2 and BaNi2(AsO4)2. *Journal of Magnetism and Magnetic Materials* **15-18**, 1021-1022 (1980). https://doi.org/10.1016/0304-8853(80)90869-0

60 Gao, B. *et al.* Spin waves and Dirac magnons in a honeycomb-lattice zigzag antiferromagnet BaNi 2 (AsO 4) 2. *Physical Review B* **104**, 214432 (2021). https://doi.org/10.1103/PhysRevB.104.214432

***Supplementary Information***

# Magnetoelectric Control of Antiferromagnetic Domains in a *PT*-Symmetric Cairo Lattice

Jeongsoo Park[1], Ana-Marija Nedić[2], Pahuni Jain[2], Shukun Li[1], Shangjie Zhang[3], Saegyeol Jung[3], Frank Y. Gao[3], Edoardo Baldini[3], Chris Leighton[2], Turan Birol[2], Yiqing Hao[4*], and Xianghan Xu[1*]

*[1]School of Physics and Astronomy, University of Minnesota Twin Cities, Minneapolis, MN 55455, USA*

*[2]Department of Chemical Engineering and Materials Science, University of Minnesota Twin Cities, Minneapolis, MN 55455, USA*

*[3] Department of Physics, The University of Texas at Austin, Austin, TX 78712, USA*

*[4] Neutron Division, Oak Ridge National Laboratory, Oak Ridge, TN 37831, USA*

haoy@ornl.gov

xu001395@umn.edu

**Table S1.** Crystallographic data including Wyckoff positions, atomic coordinates, occupancies, and equivalent isotropic atomic displacement parameters (in $Å^2$) for $K_2CoP_2O_7$ obtained from single-crystal neutron diffraction refinement at 5 K. Magnetic space group $Pn'nm$, No. 58.395, $a = b = 7.8855(1)$ Å, $c = 11.2378(1)$ Å, $\alpha = \beta = \gamma = 90°$.

| Atom | Wyckoff | $x$ | $y$ | $z$ | Occupancy | $U_{iso}$ |
| --- | --- | --- | --- | --- | --- | --- |
| **K1** | 4g | 0.31360 | 0.31360 | 0.00000 | 1.000 | 0.013 |
| **K2** | 4g | 0.84900 | 0.14600 | 0.00000 | 1.000 | 0.012 |
| **Co** | 4f | 0.00000 | 0.50000 | 0.25000 | 1.000 | 0.013 |
| **P** | 8h | 0.13240 | 0.13900 | 0.28526 | 1.000 | 0.012 |
| **O1** | 4e | 0.00000 | 0.00000 | 0.33550 | 1.000 | 0.015 |
| **O2** | 8h | 0.13650 | 0.13610 | 0.15215 | 1.000 | 0.015 |
| **O3** | 8h | 0.30100 | 0.08090 | 0.34310 | 1.000 | 0.011 |
| **O4** | 8h | 0.42490 | 0.80410 | 0.84310 | 1.000 | 0.018 |

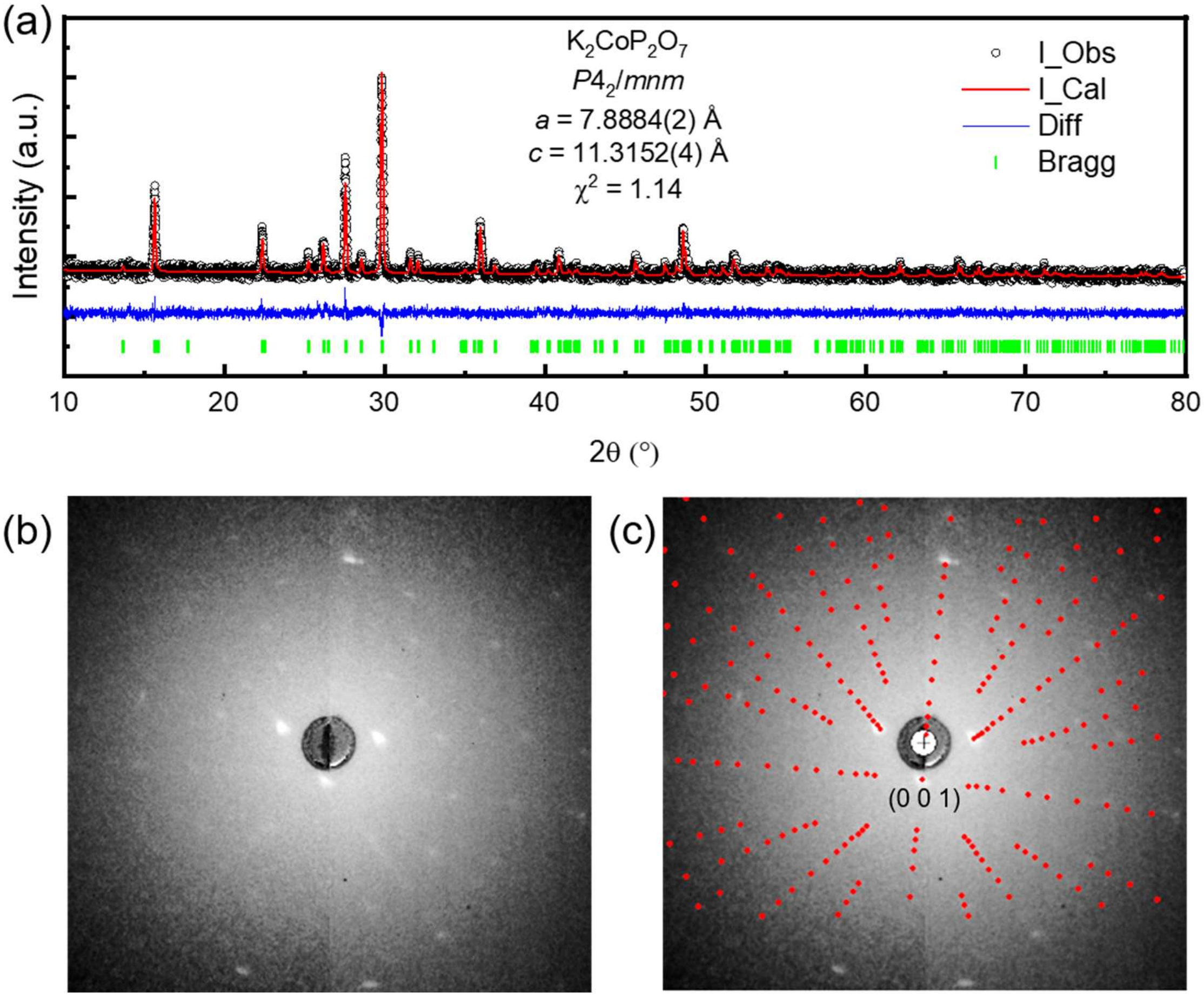

**Figure S1.** (a) Room-temperature (300 K) powder X-ray diffraction pattern with Rietveld refinement. The observed (black circles), calculated (red line), and difference (blue line) profiles are shown, with green vertical ticks indicating the expected Bragg reflection positions. (b) X-ray Laue diffraction pattern from a representative single crystal. (c) The corresponding indexed Laue pattern along the [001] crystallographic direction, confirming the single-crystalline nature and orientation of the sample.

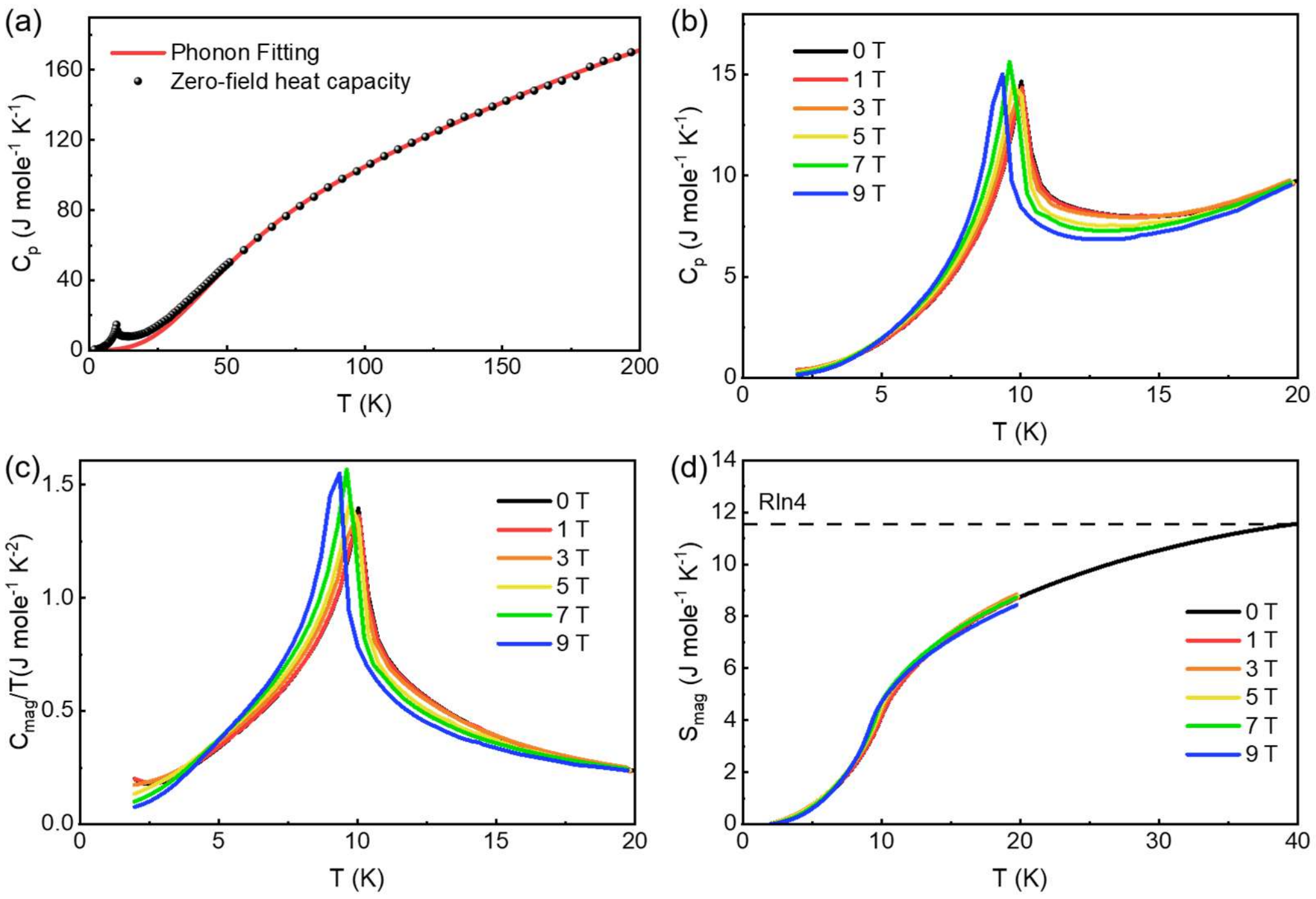

**Figure S2**. (a) Zero-field heat capacity as a function of temperature along with the phonon-contribution fitting using a two-component Debye model, i.e., $C_{\text{lat}}(T) = c_1 C_D(T, \Theta_{D1}) + c_2 C_D(T, \Theta_{D2})$, where $C_D$ represents the Debye heat capacity, and $\Theta_{D1}$ and $\Theta_{D2}$ are the characteristic Debye temperatures. The fitting yields $\Theta_{D1} = 249.9\ K$ and $\Theta_{D2} = 1004.2$ K. $c_1$ and $c_2$ are fixed to 5 and 7 for the five heavier atoms (2 K, 1 Co, and 2 P) and seven lighter oxygen atoms per formula unit, respectively. (b) Temperature dependence of the heat capacity measured under various magnetic fields from 0 to 9 T along the *a* axis. A distinct λ anomaly corresponding to the magnetic phase transition is observed near 10 K. The peak position shifts to slightly lower temperatures with increasing magnetic field. (c) Magnetic heat capacity divided by temperature ($C_{mag}/T$) as a function of temperature under various fields, with the phonon contribution (see panel (a)) subtracted. (d) Temperature evolution of the magnetic entropy from integration of $C_{mag}/T$, saturating close to $R\ln(4)$, as expected for an $S = 3/2$ system.

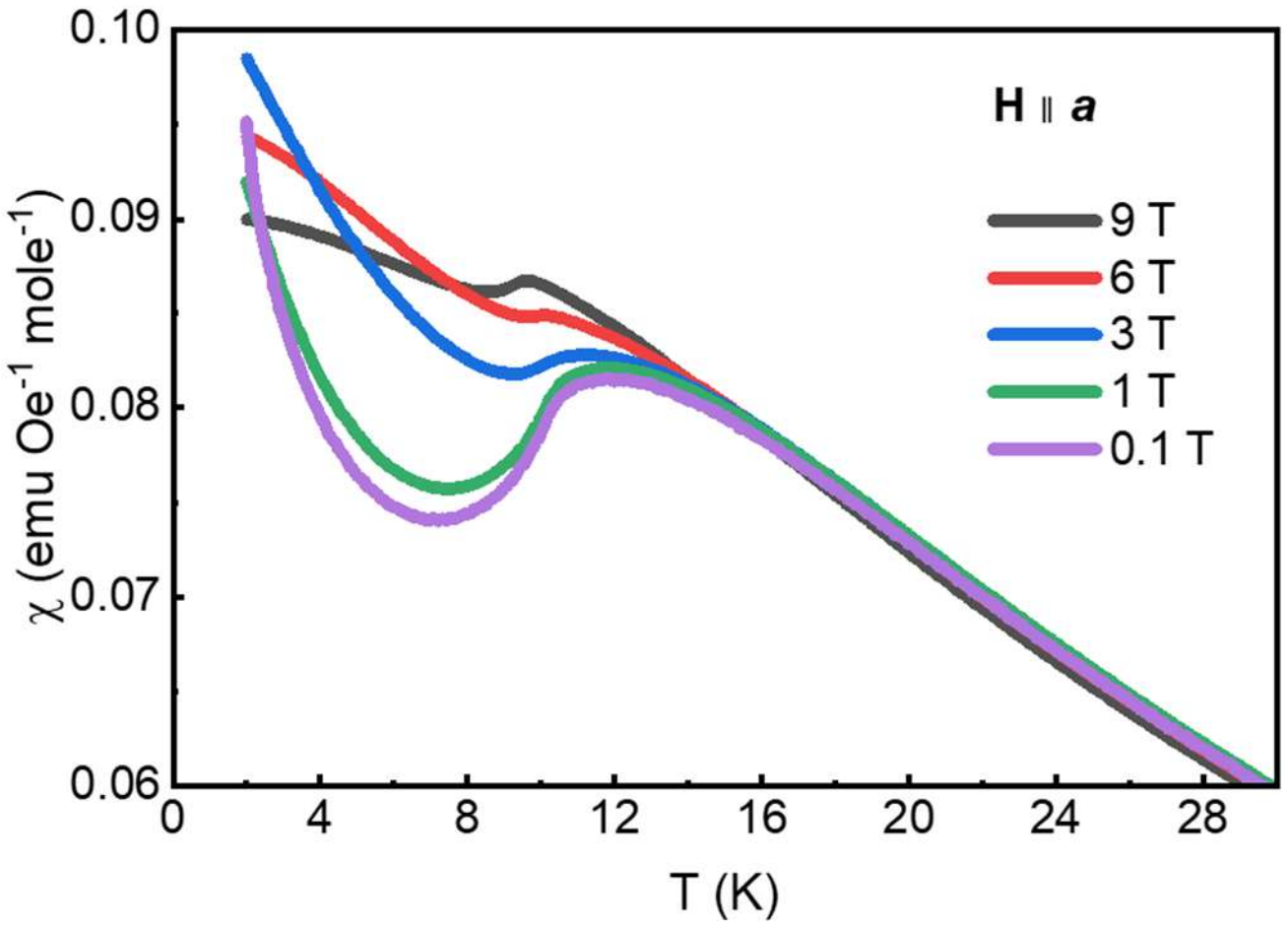

**Figure S3.** Magnetic susceptibility *vs*. temperature curves at various fields along the *a* axis.

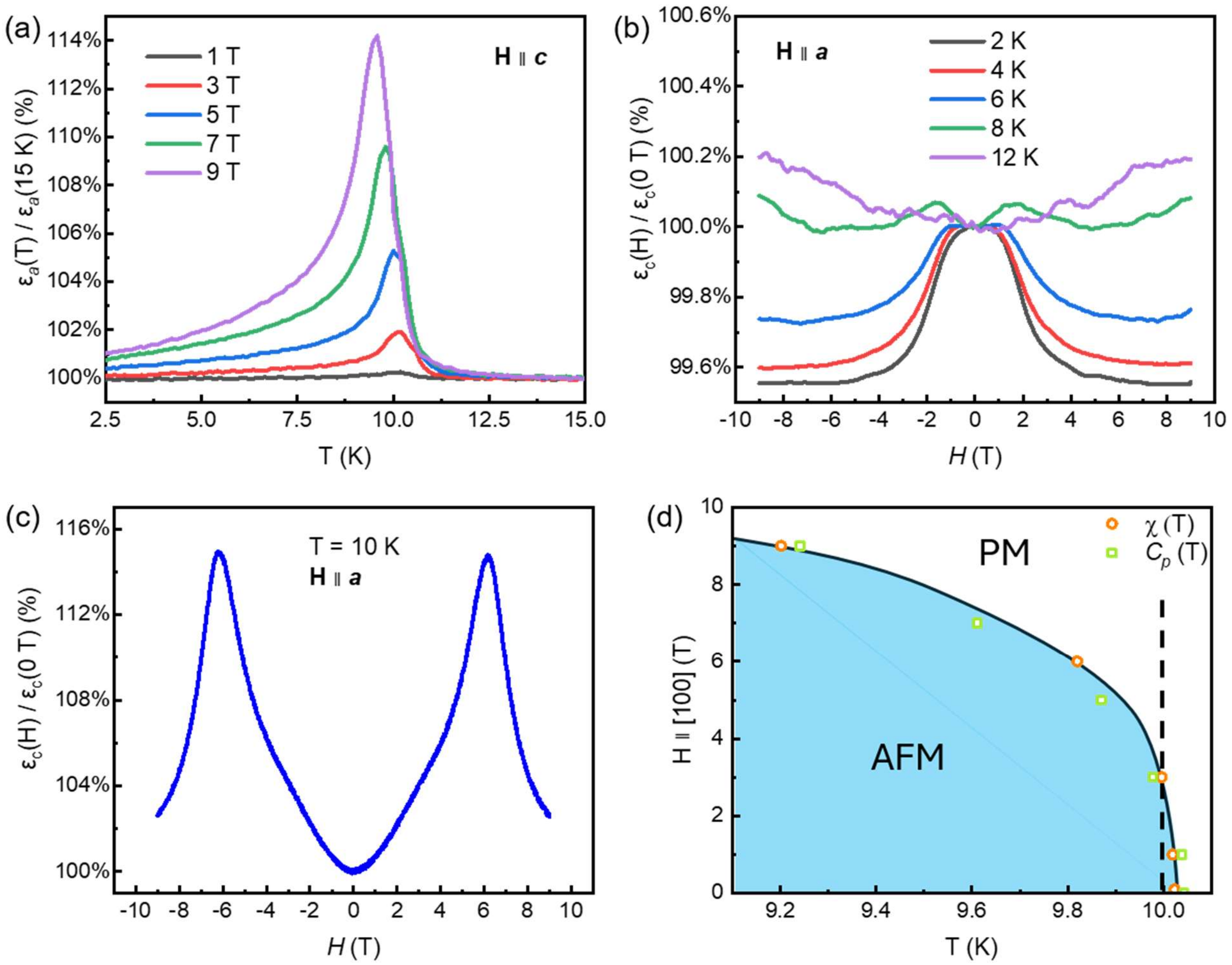

**Figure S4.** (a) Relative dielectric permittivity measured along *a* as a function of temperature in various magnetic fields applied along *c*. (b) Relative dielectric permittivity measured along *c* as a function of magnetic field applied along *a* at different temperatures and (c) at 10 K. (d) Magnetic phase diagram constructed from the transitions identified in the temperature-dependent heat capacity data (Fig. S2) and magnetic susceptibility data (Fig. S3). The paramagnetic (PM) to AFM phase boundary is drawn as a guide to the eye. The vertical dashed line indicates the field-dependent measurement path in (c), which crosses the magnetic phase boundary. The discrepancy between the critical field inferred from the phase diagram and the observed peak position in (c) may arise from differences in thermometer calibration between the measurement setups.

## Supplementary Note 1.

*Quantitative determination of $90^o$ AFM domain population from neutron diffraction data*

Below $T_N$, the crystal contains two types of AFM domains related by a 90° rotation about the $c$ axis: Domain A, with the Néel vector parallel to $\pm a$ (volume fraction $c_a$), and Domain B, with the Néel vector parallel to $\pm b$ (volume fraction $c_b$). The 180° partners within each type give identical unpolarized intensities and are included in $c_a$ and $c_b$. Since neutrons probe only the magnetic moment component perpendicular to **Q**, the (1, 0, 1) reflection is strong (“bright”) in Domain B and weak (“dark”) in Domain A, and the roles are reversed for (0, 1, 1). We denote the dark and bright magnetic structure factors by $\alpha$ and $\beta$. The refined structure is slightly orthorhombic, so the nuclear structure factor of a given reflection also depends on the domain. We define $F_a$ and $F_b$ as the nuclear structure factors of (1, 0, 1) in Domains A and B, respectively; the 90° rotation interchanges them for (0, 1, 1). All structure factors were calculated with Mag2Pol from the refined magnetic structure (Table S1), with Domain A generated by a 90° twin operation, and are listed in Table S2.

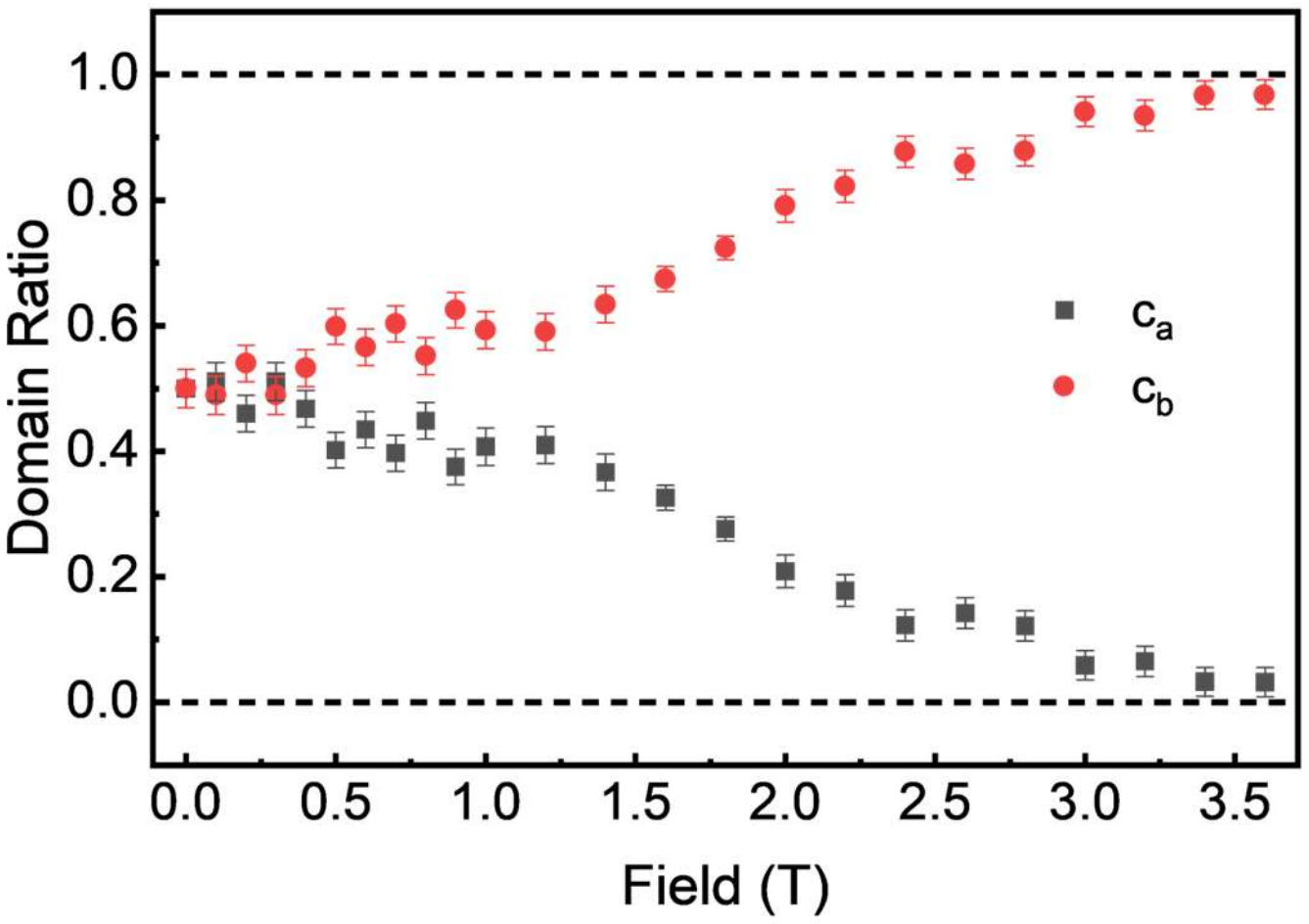

**Figure S5.** Magnetic-field dependence of the AFM domain populations. Volume fractions of Domain A ($c_a$, $\mathbf{L} \parallel \pm\boldsymbol{a}$; black squares) and Domain B ($c_b$, $\mathbf{L} \parallel \pm\boldsymbol{b}$; red circles) as a function of magnetic field applied along the $a$ axis, extracted from the integrated intensities of the (1, 0, 1) and (0, 1, 1) reflections in Fig. 3(c) using Eqs. (S1)–(S5). Error bars are obtained from Eq. (S6). The dashed lines mark $c = 0$ and $c = 1$. Equal domain populations at zero field are assumed by the normalization of the intensities.

**Table S2.** Calculated magnetic ($Q_m$) and nuclear ($F_n$) structure factors of the two AFM domains (Mag2Pol units).

| Reflection | Domain A, $Q_m$ | Domain A, $F_n$ | Domain B, $Q_m$ | Domain B, $F_n$ |
| --- | --- | --- | --- | --- |
| (1, 0, 1) | $\alpha = 1.62$ | $F_a = 1.03$ | $\beta = 2.90$ | $F_b = 1.18$ |
| (0, 1, 1) | $\beta = 2.90$ | $F_b = 1.18$ | $\alpha = 1.62$ | $F_a = 1.03$ |

The measured intensities are linear combinations of the contributions from the two domains, scaled by a common factor $N$:

$$I(1,0,1) = N[(\alpha^2 + F_a^2)c_a + (\beta^2 + F_b^2)c_b] \qquad \text{(S1)}$$

$$I(0,1,1) = N[(\beta^2 + F_b^2)c_a + (\alpha^2 + F_a^2)c_b] \qquad \text{(S2)}$$

$$c_a + c_b = 1 \qquad \text{(S3)}.$$

Adding Eqs. (S1) and (S2) and using Eq. (S3) eliminates the domain fractions and determines the scale factor at each field:

$$N = \frac{I(1,0,1) + I(0,1,1)}{\alpha^2 + \beta^2 + F_a^2 + F_b^2} \qquad \text{(S4)}.$$

Subtracting Eq. (S2) from Eq. (S1) gives the population difference $\Delta \equiv c_a - c_b$:

$$\Delta = \frac{I(1,0,1) - I(0,1,1)}{N[(\alpha^2 + F_a^2) - (\beta^2 + F_b^2)]} \qquad \text{(S5)}$$

so that $c_a = (1 + \Delta)/2$ and $c_b = (1 - \Delta)/2$. With the values in Table S2, $\alpha^2 + F_a^2 = 3.6853$ and $\beta^2 + F_b^2 = 9.8024$. The background-subtracted integrated intensities of both reflections were normalized to their zero-field values, which corresponds to assuming equal domain populations ($c_a = c_b = 1/2$) at $H = 0$.

Substituting Eq. (S4) into Eq. (S5) gives $\Delta = (S/D)\,[I(1,0,1) - I(0,1,1)]/[I(1,0,1) + I(0,1,1)]$, with $S = \alpha^2 + \beta^2 + F_a^2 + F_b^2 = 13.4877$ and $D = (\alpha^2 + F_a^2) - (\beta^2 + F_b^2) = -6.1171$. Assuming independent statistical errors $\sigma_{101}$ and $\sigma_{011}$ on the two intensities, the uncertainty on the domain fractions is

$$\sigma_{c_a} = \sigma_{c_b} = \left|\frac{S}{D}\right| \frac{\sqrt{I(0,1,1)^2\,\sigma_{101}^2 + I(1,0,1)^2\,\sigma_{011}^2}}{[I(1,0,1) + I(0,1,1)]^2} \qquad \text{(S6)}$$

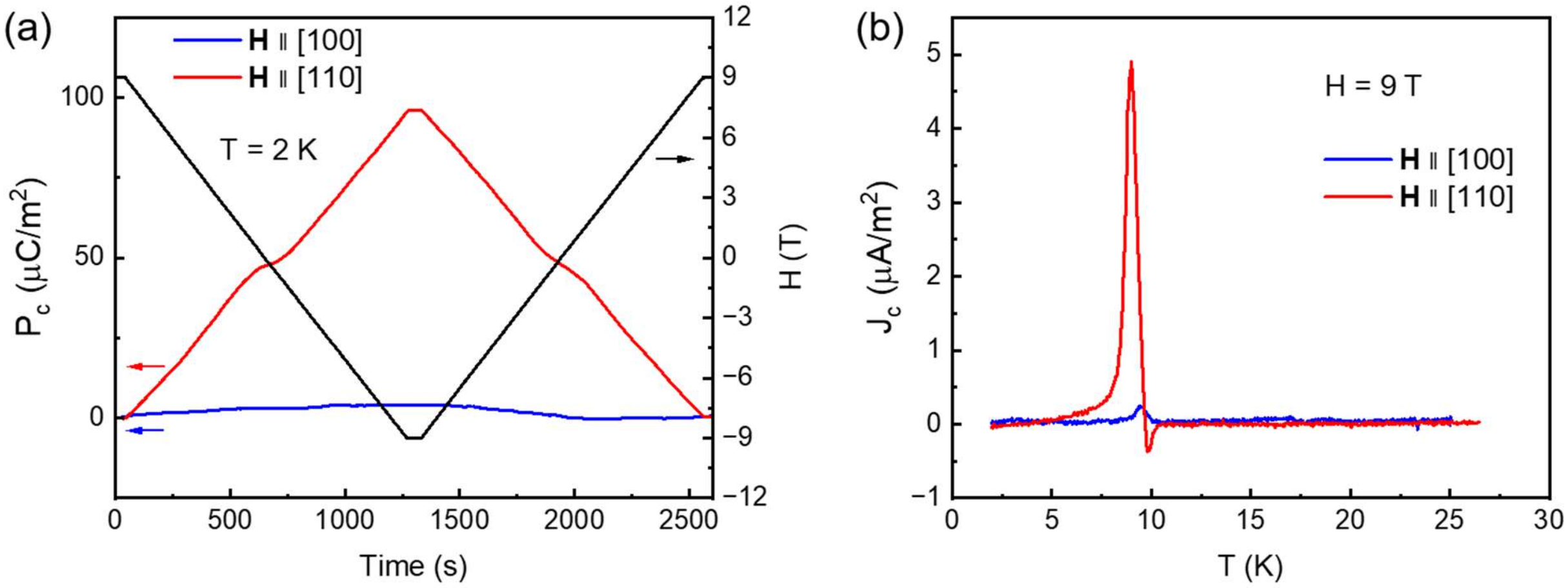

**Figure S6.** (a) Time-dependent polarization along [001] under magnetic fields applied along [100] and [110], obtained by integrating the data in Fig. 6(f). The polarization change of approximately 100 $\mu C/m^2$ between −9 and +9 T corresponds to twice the polarization induced at 9 T (~50 $\mu C/m^2$), consistent with the pyroelectric measurements shown in Fig. 6(h). (b) Comparison of the pyroelectric responses under magnetic fields applied along [100] and [110].

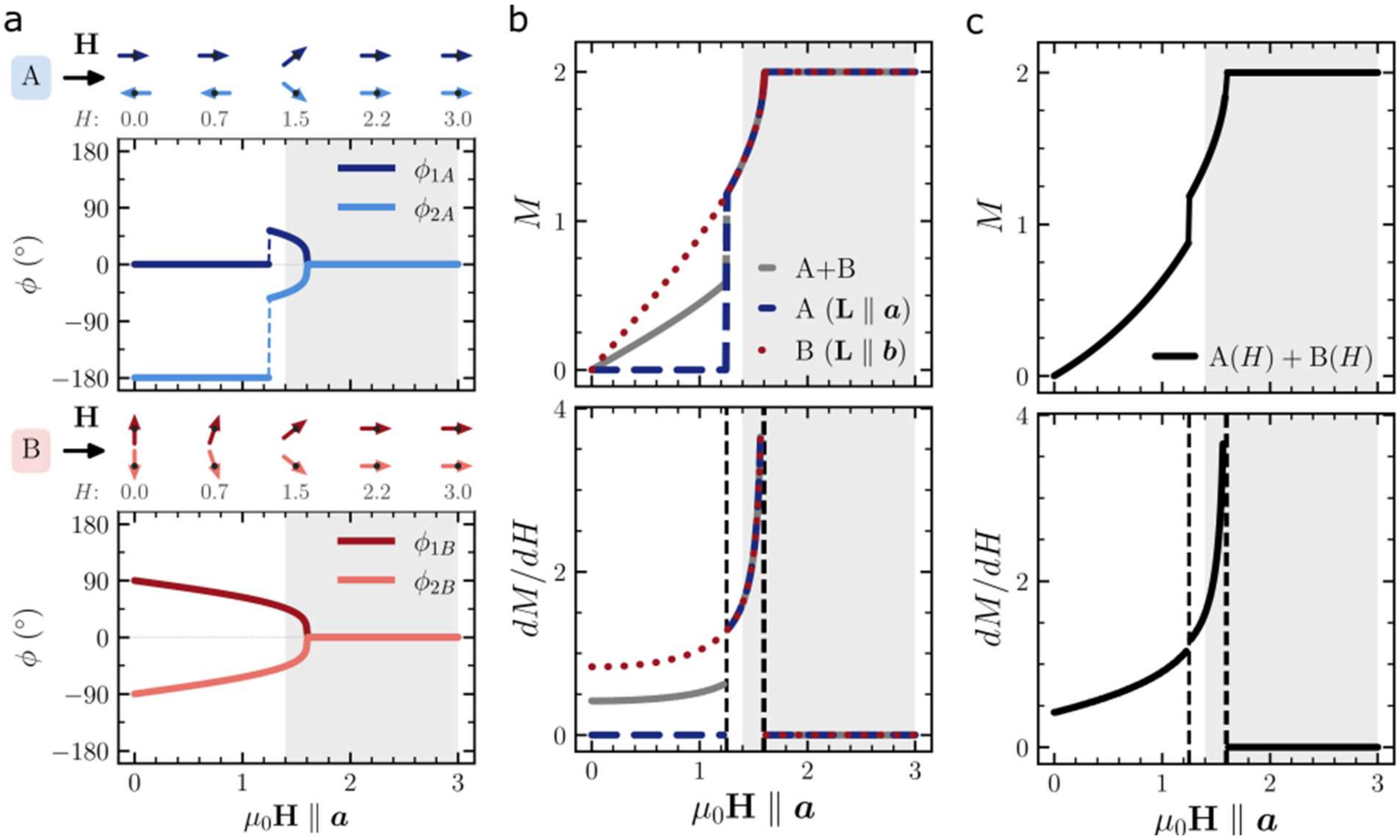

**Figure S7.** Magnetic-field behavior of the model without biquadratic anisotropy ($K_{biq} = 0$). (a) Evolution of the two magnetic domains under an applied field $\mathbf{H} \parallel \boldsymbol{a}$. The top and bottom panels show Domains A and B, respectively, represented by the in-plane angles $\varphi_A$ (blue) and $\varphi_B$ (red) of the two sublattice spins $\mathbf{S}_A$ and $\mathbf{S}_B$, measured from the crystallographic *a* axis. Insets illustrate representative spin configurations at selected fields. (b, c) Corresponding magnetization $M$ and differential susceptibility $dM/dH$ as functions of the applied field $\mathbf{H} \parallel \boldsymbol{a}$ for Domains A (blue), B (red), and the total response (gray). Panel (b) assumes equal, field-independent domain populations, $N_A^0 = N_B^0 = 0.5$, whereas panel (c) incorporates field-dependent growth of Domain B, $N_B(H) = N_B^0 + \lambda H$, with $\lambda = 0.2$. All panels are calculated using $J_{AFM} = 1.0$, $K_4 = -0.1$, $K_{biq} = 0.0$, and $g\mu_B = 1.0$. The shaded regions in all panels denote the higher-field range beyond the experimentally measured fields considered in this work, approaching the fully saturated spin configuration.

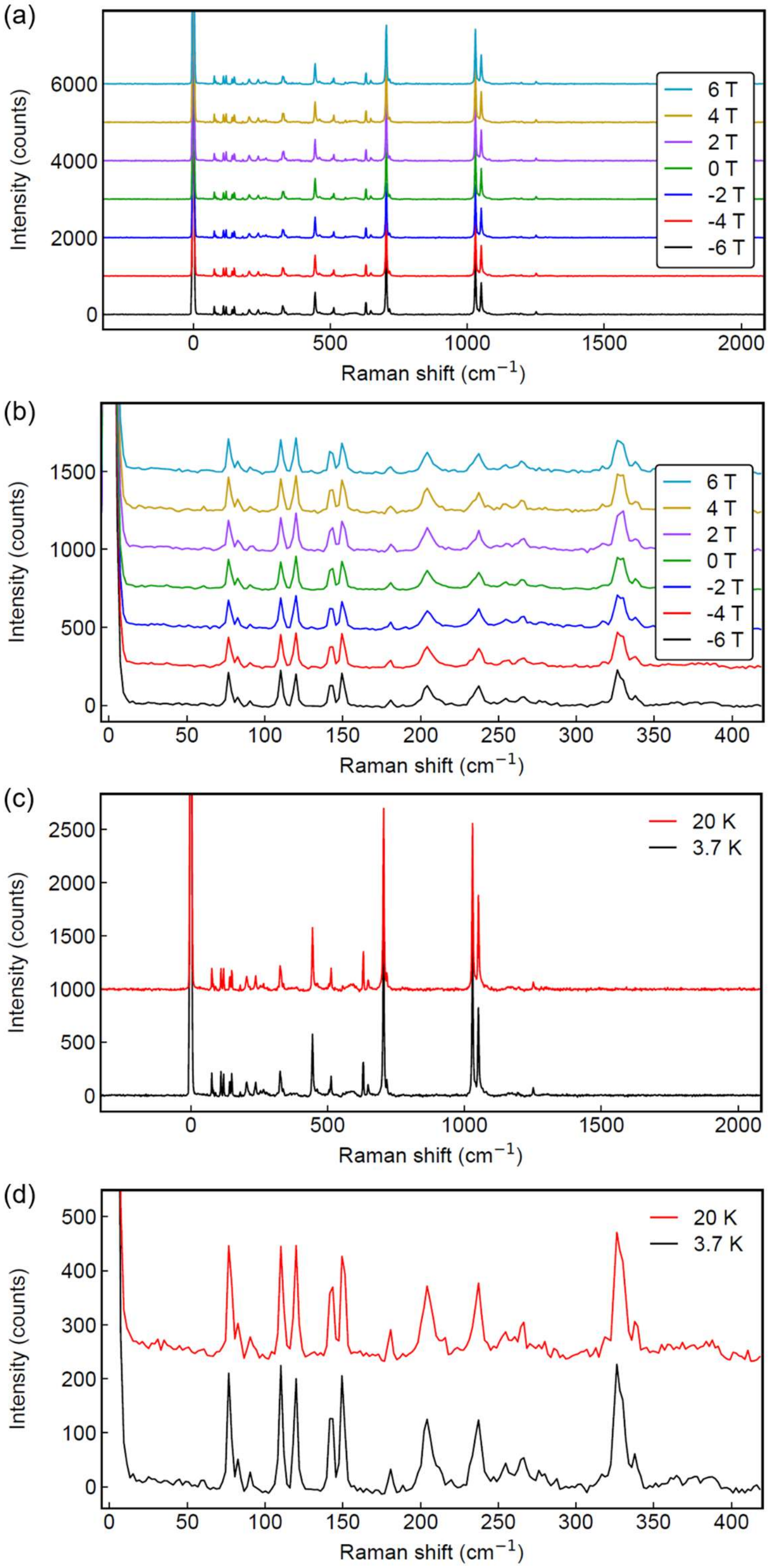

**Figure S8.** Raman spectra measured under different magnetic fields along $c$ and temperatures. (a) Full-range Raman spectra collected under magnetic fields from −6 to 6 T. (b) Enlarged view of the low-frequency region (0–400 $cm^{-1}$) in (a). (c) Full-range Raman spectra measured at 3.7 and 20 K. (d) Enlarged view of the low-frequency region (0–400 $cm^{-1}$) in (c). The spectra are vertically offset for clarity.

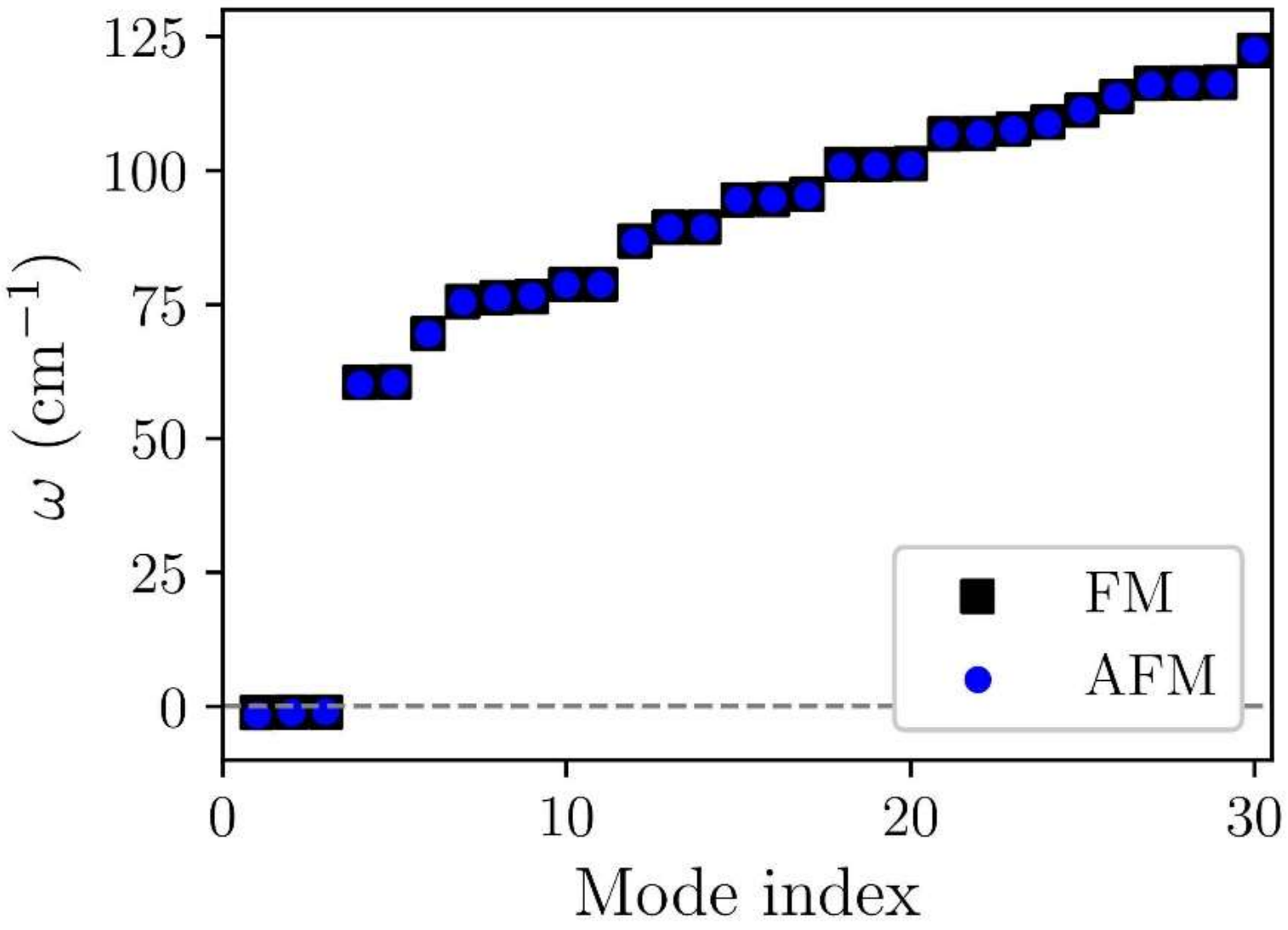

**Figure S9.** Calculated zone-center phonon frequencies ($\omega$) as a function of phonon mode index for $K_2CoP_2O_7$ in the FM (black squares) and experimentally reported AFM (blue circles) spin configurations. The phonon modes are indexed in order of increasing frequency. The maximum difference in phonon frequencies between the two magnetic configurations is below 0.5 $cm^{-1}$.